\documentclass{SciPost}

\hypersetup{
    colorlinks,
    linkcolor={red!50!black},
    citecolor={blue!50!black},
    urlcolor={blue!80!black}
}

\usepackage[bitstream-charter]{mathdesign}
\DeclareSymbolFont{usualmathcal}{OMS}{cmsy}{m}{n}
\DeclareSymbolFontAlphabet{\mathcal}{usualmathcal}

\fancypagestyle{SPstyle}{
\fancyhf{}
\lhead{\colorbox{scipostblue}{\bf \color{white} ~SciPost Physics }}
\rhead{{\bf \color{scipostdeepblue} ~Submission }}

\fancyfoot[C]{\textbf{\thepage}}
}

\usepackage{epsf}
\usepackage{bm}
\usepackage{hyperref}
\usepackage{amsmath,mathtools}
\usepackage{array}
\usepackage{enumerate,dsfont}
\usepackage{dcolumn,multirow}
\usepackage[utf8]{inputenc}
\usepackage{xcolor}
\usepackage{tikz-cd}
\usepackage{ulem}
\renewcommand{\emph}[1]{{\it #1}}

\newcommand{\hc}{\hat c}
\newcommand{\hf}{\hat f}

\newcommand{\im}{\mathrm{Im}}
\newcommand{\re}{\mathrm{Re}}

\newcommand{\Tr}{\operatorname{Tr}}

\newcommand{\ket}[1]{\lvert #1\rangle}
\newcommand{\bra}[1]{\langle #1\rvert}

\begin{document}

\pagestyle{SPstyle}

\begin{center}{\Large \textbf{\color{scipostdeepblue}{
Emergent Poisson Operator Growth and Stochastic CFT in the Disorder-Free Sachdev-Ye-Kitaev Model \\
}}}\end{center}

\begin{center}\textbf{
Zhi-Xing Lin\textsuperscript{1,$\star$},
Hironobu Yoshida\textsuperscript{1,2,3,$\star$}, 
Tian-Hua Yang\textsuperscript{1,$\star$},
Weijun Wu\textsuperscript{1} and
Shinsei Ryu\textsuperscript{1,$\dagger$}
}\end{center}

\begin{center}
{\bf 1} Department of Physics, Princeton University, Princeton, New Jersey, 08544, USA
\\
{\bf 2} Department of Physics, The University of Tokyo, Hongo, Bunkyo-ku, Tokyo 113-0033, Japan
\\
{\bf 3} Nonequilibrium Quantum Statistical Mechanics RIKEN Hakubi Research Team, RIKEN Pioneering Research Institute (PRI), Wako, Saitama 351-0198, Japan
\\[\baselineskip]
$\star$ {\small These authors contributed equally to this work.}\\
$\dagger$ \href{mailto:shinseir@princeton.edu}{\small shinseir@princeton.edu}
\end{center}

\section*{\color{scipostdeepblue}{Abstract}}
\textbf{\boldmath{%
The disorder-free Sachdev-Ye-Kitaev (SYK) model has recently been proposed as an exactly solvable many-body model that possesses a range of exotic properties. In this work, we systematically investigate its spectral properties and operator dynamics.
By exactly solving the operator dynamics, we uncover universal relaxation in the operator size statistics, governed by the single-particle dispersion, together with an emergent Poisson-like structure in the asymptotic operator growth. 
Furthermore, the infinite-temperature autocorrelation functions resemble a one-dimensional system with ballistic transport, despite the system being all-to-all coupled. In the presence of onsite dissipation, this behavior crosses over to diffusive-like relaxation.
We attribute these phenomena to the emergence of an effective stochastic conformal field theory in the system. Specifically, the correlation functions are similar to those of a chiral Dirac fermion with random velocity.
}}

\vspace{\baselineskip}

\noindent\textcolor{white!90!black}{%
\fbox{\parbox{0.975\linewidth}{%
\textcolor{white!40!black}{\begin{tabular}{lr}%
  \begin{minipage}{0.6\textwidth}%
    {\small Copyright attribution to authors. \newline
    This work is a submission to SciPost Physics. \newline
    License information to appear upon publication. \newline
    Publication information to appear upon publication.}
  \end{minipage} & \begin{minipage}{0.4\textwidth}
    {\small Received Date \newline Accepted Date \newline Published Date}%
  \end{minipage}
\end{tabular}}
}}
}


\vspace{10pt}
\noindent\rule{\textwidth}{1pt}
\tableofcontents
\noindent\rule{\textwidth}{1pt}
\vspace{10pt}


\section{Introduction}
\label{sec:intro}

The Sachdev-Ye-Kitaev (SYK) model~\cite{SachdevYe1993,Kitaev2015,Kitaev2014,Sachdev2015} serves as a paradigmatic playground for the study of many-body quantum chaos. Its many-body coupling structure gives rise to strongly interacting physical phenomena, while the disorder averaging in the large-$N$ limit makes a wide range of physical properties analytically tractable. These include spectral properties~\cite{Polchinski2016,Garcia2016,Garcia2017,You2017}, correlation functions~\cite{Jevicki2016,Maldacena2016,MaldacenaShenkerStanford2016,Gross2017}, operator growth~\cite{Roberts2018,Qi2019,Lucas2020,Zhang2023}, as well as extensions to open quantum systems~\cite{Chen2017,Zhang2019,Haldar2020,Cheipesh2021,Zanoci2022,Kulkarni2022,Sa2022,GarciaGarcia2023,Kawabata2023,BhattacharjeeCao2023,Liu2024,Almheiri2024}. 
Recently, a disorder-free variant of the SYK model has been proposed~\cite{Lau2021,Ozaki2025,Fukai2026,Ozaki2026,mukherjee2026}, where the coupling coefficients of all terms are chosen to be constant. In the $q=2$ case, the Hamiltonian reads
\begin{equation}
 H=-\frac1n\sum_{1\leq j<k<\ell<r\leq 2n}
 \gamma_j\gamma_k\gamma_\ell\gamma_r.
 \label{eq:cleanSYK}
\end{equation}
This model is also solvable as it can be related to the square of a free fermion model $H_2$ by $H\propto H_2^2+C$. Consequently, this model follows Poisson spectral statistics~\cite{Ozaki2025,Lau2021} and does not experience quantum chaos. However, it remains a genuinely interacting model where exotic spectral and dynamical phenomena can emerge~\cite{Ozaki2025,Fukai2026}.

One particularly interesting question concerns the nature of operator growth in this solvable interacting model. Operator growth is the process where initially simple operators evolve into increasingly complex operators under many-body interactions, and has been extensively studied in the context of quantum chaos and information scrambling~\cite{Parker2019,Khemani2018,Nahum2018,vonKeyserlingk2018,XuSwingle2019,Schuster2023,swingle2016,yang2026}, where it is related to out-of-time-ordered correlators (OTOCs)~\cite{swingle2018,Garcia2022,xu2024}. Interestingly, Ozaki and Katsura~\cite{Ozaki2025} studied OTOCs in the disorder-free SYK model and observed phenomena similar to those in chaotic quantum systems, despite this model being not chaotic in nature. This motivates a more systematic investigation of operator growth in this model and the underlying mechanism.

In this Article, we leverage the exact solvability to fully characterize the operator dynamics of the disorder-free SYK model. The model can be diagonalized by resolving a twisted translation symmetry~\cite{Ozaki2025}, which gives rise to momentum sectors despite the system being all-to-all coupled. Using this result, we obtain closed-form solutions of the Heisenberg-picture evolution of an initial operator. In momentum space, we find that operator growth happens as an initially small operator gets dressed by opposite-momentum pairs (see Fig.~\ref{fig:bandwidth_scaling}(a)). This structure implies that the operator size distribution at late times follows a Poisson distribution, distinct from the known behaviors of operator growth in chaotic systems.

We further compute the two-point correlation functions in this system. The momentum-space autocorrelation function is found to have the asymptotic form $C_q(t)\sim e^{-2\cot(q/2)t}$ at late times. Notably, near the $\pi$-mode where the decay is slowest, the correlation function is approximated by $e^{-(\pi-q)t}$, resembling a one-dimensional (1d) system with dynamical exponent $z=1$~\cite{sirker2009diffusion,Alvaredo2016,bertini2016transport,malvania2021,ilievski2017ballistic,Doyon2025}; indeed, the real-space autocorrelation function has asymptotic behavior $C_\text{loc}(t) \sim t^{-1}$. More surprisingly, we find that as onsite dissipation is added to the system, the behavior comes to resemble a 1d system with $z=2$~\cite{sirker2009diffusion,Nardis2019,morningstar2023,Doyon2022}, with $C_\text{loc}(t) \sim e^{-2\Gamma t} \sqrt{\Gamma/t}$. These behaviors are reminiscent of a free particle in 1d system whose dynamics becomes diffusive under dissipation, despite our underlying model being neither 1d nor free.

To explain these behaviors, we formulate an effective stochastic conformal field theory (CFT)~\cite{Bernard2017} that describes the long-time behavior of the correlations in this model. The theory emerges from an interplay of the freeness and quartic nature of the model: the system behaves as an $H_2$-like free particle whose dispersion gets dressed by a mean field resulting from the presence of all other modes. For a closed system at infinite temperature, this mean field is random but constant in time, while with dissipation it becomes fluctuating. We show that the correlation functions of $H$ are reproduced by a chiral Dirac fermion with its velocity proportional to this random field. This reproduces the ballistic-to-diffusive crossover observed in the exact operator dynamics.

The remainder of this paper is organized as follows. In Sec.~\ref{sec:symm&spectrum}, we introduce the disorder-free SYK model and determine its many-body spectrum by inspecting the underlying symmetry. 
We further reveal unconventional thermodynamic scalings arising from the singular single-particle dispersion. In Sec.~\ref{sec:operator_dynamics}, we exactly solve the operator dynamics and characterize operator growth through the operator-size moment generating function (OSMGF), demonstrating a Poisson-like structure emerges at late times in the thermodynamic limit. 
We then proceed to analyze the asymptotic relaxation of momentum-resolved and local Majorana autocorrelators, identifying a hydrodynamic-like scaling reminiscent of ballistic transport, which crosses over to diffusive-like behavior in the presence of dissipation. 
Motivated by these findings, we develop an effective stochastic CFT in Sec.~\ref{sec:stochastic_CFT} that provides a unified interpretation of these unusual relaxation dynamics. Finally, we summarize our findings and discuss a few open-ended directions in Sec.~\ref{sec:conclusion}.

\section{Symmetries and Spectrum of the Model}
\label{sec:symm&spectrum}

\subsection{Symmetry and diagonalization}
\label{subsec:diagonalization}

\begin{figure}[!htbp]
    \centering
    \includegraphics[width=\textwidth]{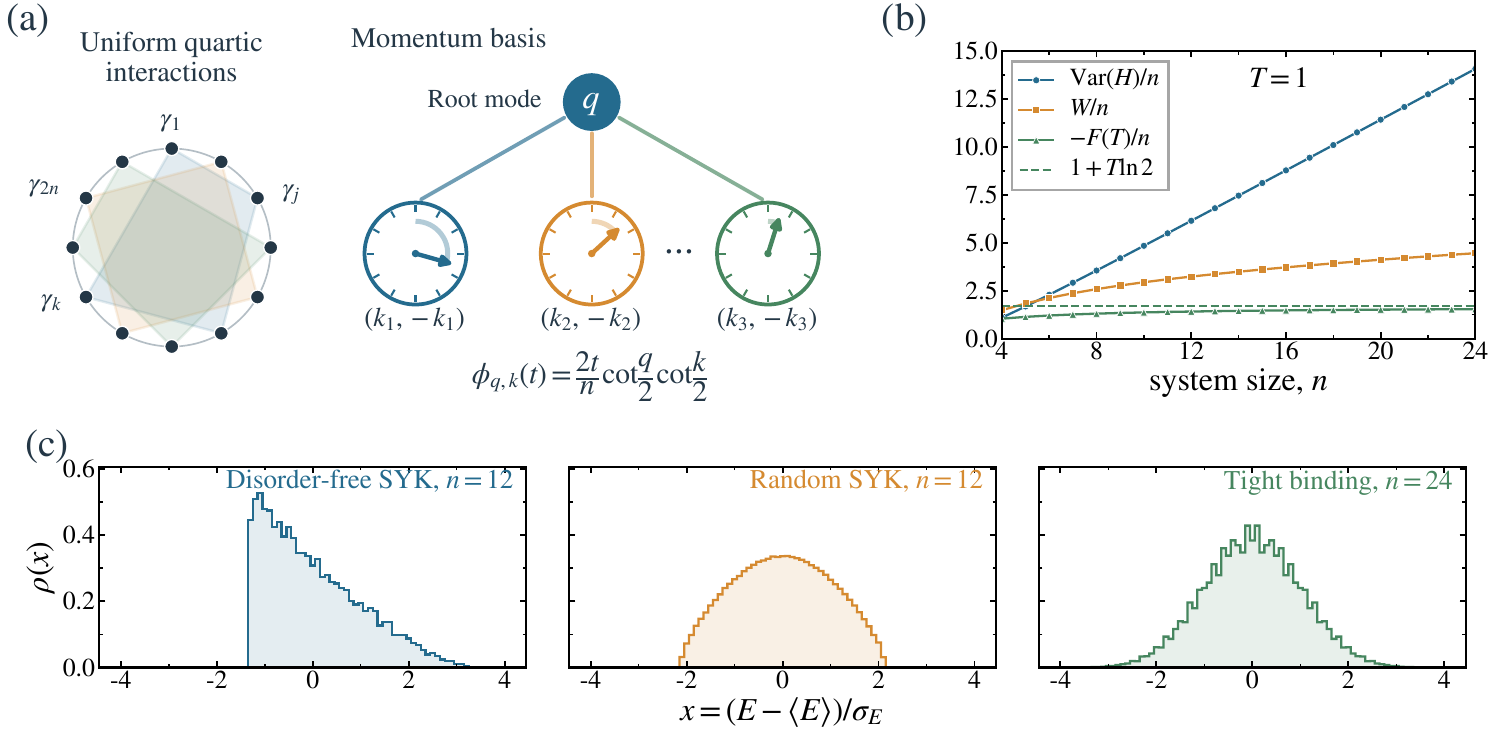}
    \caption{Spectral properties and operator dynamics of the disorder-free SYK model. (a) The disorder-free SYK model features uniform all-to-all quartic interactions among $2n$ Majorana modes. Its operator dynamics acquires a simple picture in the momentum basis: a root mode $q$ controls coherent oscillations in every other momentum sector $(k, -k)$, with phase set by $\phi_{q, k}(t)$. (b) The spectral quantities, $\mathrm{Var}(H)/n, W/n$ and $-F(T)/n$ at $T=1$ exhibit distinct scalings with system size. While the spectral variance and bandwidth grow superextensively, the free energy density approaches a constant as $n$ grows, yielding an extensive free energy. The dashed line indicates the thermodynamic limit $-F(T) /n \to 1+T \log 2$. (c) The density of states exhibits distinct distributions for the disorder-free SYK model, random SYK model~\cite{Garcia2017}, and 1d free fermion chain. Each spectrum is centered and normalized as $x=(E-\langle E \rangle)/\sigma_E$. Data are shown for $n=12$ in both the disorder-free and random SYK models, and $n=24$ in the free fermion chain. }
    \label{fig:bandwidth_scaling}
\end{figure}

We consider a system of $2n$ Majorana operators satisfying $\{\gamma_j,\gamma_k\}=2\delta_{jk}$, governed by the disorder-free SYK Hamiltonian introduced in Eq.~\eqref{eq:cleanSYK} (as shown in Fig.~\ref{fig:bandwidth_scaling}(a)). The model is known to be exactly solvable since $H$ can be expressed as the square of a quadratic free-fermion Hamiltonian~\cite{Ozaki2025}:
\begin{equation}
 H=\frac{H_2^2}{2n}-\left(n-\frac12\right),
 \qquad H_2=i \sum_{j<k}\gamma_j\gamma_k.
 \label{eq:square}
\end{equation}
The overall factor $1/n$ is introduced to ensure a proper thermodynamic limit and reasonable dynamic timescales (see discussions in Sec.~\ref{subsec:spectrum-and-thermo-scaling}). 
Notably, even though $H$ is exactly solvable, the model is genuinely interacting and non-trivial. For instance, the model experiences operator growth, which would be absent in a genuinely free model.

To diagonalize the model, we start by inspecting the symmetry of $H$. At first glance, the uniform all-to-all couplings in Eq.~\eqref{eq:cleanSYK} seem to suggest an $S_{2n}$ permutation symmetry, as all Majoranas appear to have equal footing. Indeed, this is the case in the conventional random SYK model under disorder average~\cite{Maldacena2016}. However, such permutation symmetry is broken in the disorder-free SYK model as arbitrary permutations introduce fermion-exchange signs to the terms, which would generally change the Hamiltonian. 

Instead, $H$ possesses a twisted translational symmetry~\cite{Ozaki2025}, defined by,
\begin{equation}
 \mathcal T[\gamma_j]=
 \begin{cases}\gamma_{j+1},&j<2n,\\-\gamma_1,&j=2n.\end{cases}
 \label{eq:translation}
\end{equation}
As demonstrated in App.~\ref{app:symmetry}, this transformation preserves $H_2$ and hence $H$. The symmetry $\mathcal{T}$ is diagonalized by the Fourier modes:
\begin{equation}
\tilde{\gamma}_{q_m} = \frac{1}{2\sqrt{n}} \sum_{j=1}^{2n} e^{-i q_m j} \gamma_j,
\quad    q_m = \frac{(2m-1)\pi}{2n}, 
\end{equation}
where $m = -n+1, \cdots, n$. These modes satisfy $\tilde{\gamma}_{q}^\dagger = \tilde{\gamma}_{-q}$ and $\{\tilde{\gamma}_q, \tilde{\gamma}^\dagger_{p}\} = \delta_{qp}$. This construction is, surprisingly, identical to the Fourier transform of a 1d chain with antiperiodic boundary conditions, despite our system being all-to-all coupled.

In this basis, $H_2$ can be diagonalized (see App.~\ref{app:symmetry}) as
\begin{align}
H_2 = \sum_{m=1}^n \cot \frac{q_m}{2} \left(1- 2\tilde{\gamma}_{q_m}^\dagger \tilde \gamma_{q_m}\right).
\label{eq:H2_diagonal}
\end{align}
The resulting single-particle dispersion, $\epsilon = \cot \left(q /2\right)$, is unbounded as a function of $q$ -- which is a distinct signature of systems with long-range couplings. In particular, modes near the 0-mode have energy scaling as $O(n)$. As we demonstrate below, the singular structure of the dispersion is a key ingredient underlying the dynamics of the disorder-free SYK model.

\subsection{Spectrum and thermodynamic scaling}
\label{subsec:spectrum-and-thermo-scaling}

The diagonal form of $H_2$, together with Eq.~\eqref{eq:square}, enables us to determine the full many-body spectrum of $H$. From the canonical anti-commutation relation of Fourier modes $\tilde{\gamma}_q$, each operator $\tilde{\gamma}_{q_m}^\dagger \tilde{\gamma}_{q_m}$ acts as a fermionic occupation operator. $H_2$, and hence also $H$, is diagonal in this particle number basis. Denoting the eigenvalues of $1-2\tilde{\gamma}_{q_m}^\dagger \tilde{\gamma}_{q_m}$ by $\sigma_m = \pm 1$, the many-body spectrum of $H$ can thereby be expressed in terms of the occupation configuration $\boldsymbol\sigma = (\sigma_1, \cdots, \sigma_n)$ as, 
\begin{equation}
 E_{\boldsymbol\sigma}
 =\frac{1}{2n}\left(\sum_{m=1}^n\epsilon_m\sigma_m\right)^2
 -\left(n-\frac12\right),\qquad \sigma_m=\pm1.
 \label{eq:energies}
\end{equation}
The $2^n$ configurations of $\boldsymbol{\sigma}$ enumerate all the many-body eigenstates. 

As shown above, the single-particle dispersion $\epsilon_m$ is unbounded. We will show that this renders the model an unconventional spectral density distribution and thus thermodynamic properties. As illustrated in Fig.~\ref{fig:bandwidth_scaling}(c), the density of states (DOS) of this model exhibits a strongly right-skewed distribution, characterized by a long tail extending towards large energies, in sharp contrast to the more symmetric distributions of the random SYK model~\cite{Garcia2017} and the 1d free-fermion chain. This skewness has a remarkable impact on the thermodynamic properties of our system. In particular, many-body systems are usually globally scaled such that relevant physical quantities are extensive in the thermodynamic limit. In conventional systems,  the full bandwidth, spectral variance and free energy are all extensive. However, these three quantities have distinct scalings with system size $n$ in our model.

At finite temperature $T$, the free energy of the disorder-free SYK model can be analytically evaluated as~\cite{Ozaki2025}
\begin{equation}
    F(T) = -n(1+T \log 2)+ O(\log n), 
    \label{eq:free_energy}
\end{equation}
which is thereby extensive to leading order, justifying our choice of the energy scale. Conversely, both the full bandwidth and the spectral variance become superextensive in this model. 
At infinite temperature, orthogonality of different Majorana strings gives
\begin{equation}
 \langle H\rangle=0,\qquad
 \langle H^2\rangle =\frac1{n^2}\binom{2n}{4}
 \sim\frac23n^2.
 \label{eq:variance-energy}
\end{equation}
where the ensemble average at infinite temperature is defined through $\langle A\rangle\equiv 2^{-n}\Tr A$. Hence the spectral variance scales superextensively, $\sim n^2$.
On the other hand, the maximum energy of our system comes from the case where all $\sigma_m$ share the same sign, yielding, 
\begin{equation}
 E_{\max} \sim\frac{2}{\pi^2}n(\log n)^2, 
 \label{eq:emax}
\end{equation}
which also grows superextensively with system size. (The bandwidth is $W=E_{\max}-E_{\min}$, which shares the same scaling since $E_{\min} \sim O(n)$.)
Fig.~\ref{fig:bandwidth_scaling}(b) presents the system size dependence for all three energy quantities through exact numerics, in agreement with the above analytic derivations.

As a result, we see that the disorder-free SYK model is intrinsically thermodynamically unconventional, as no single choice of the overall scale of the Hamiltonian can render all relevant quantities extensive simultaneously. Our specific choice of scale is justified by the extensive free energy. We will also see that this is the natural timescale for the dynamics of the system.

\section{Operator Dynamics}
\label{sec:operator_dynamics}

\subsection{Exact solution of operator evolution}
\label{subsec:exact_solution}

In this Section, we compute the operator dynamics of the disorder-free SYK model analytically. We employ the ``third quantization'' method~\cite{Prosen2008}, which maps the operator space onto an auxiliary Fock space of $2n$ fermionic modes through
\begin{equation}
    O_{\bm{\alpha}} = \gamma_1^{\alpha_1} \cdots \gamma_{2n}^{\alpha_{2n}} \to \ket{O_{\bm{\alpha}}}, \quad \alpha_j \in \{0, 1\}.
    \label{eq:state-operator map}
\end{equation}
The fermionic operators on the $j$-th mode, $\{\hc_j^\dagger, \hc_j\}$, act as 
\begin{equation}
\hc_{j}\ket{O_{\bm{\alpha}}}:=\delta_{\alpha_j,1}\ket{\gamma_j O_{\bm{\alpha}}}, \quad \hc_{j}^\dagger\ket{O_{\bm\alpha}}:=\delta_{\alpha_j,0}\ket{\gamma_j O_{\bm{\alpha}}}.
\end{equation}
Notably, the fermion occupation number in the auxiliary Fock space corresponds to the size of the Majorana string, providing a natural setup to probe operator growth. In this representation, the Liouvillian takes the form,
\begin{equation}
   \mathcal{L}^\dagger =-\frac{2i}{n}\sum_{1\leq j<k<\ell<m \leq 2n}[(\hc_j^\dagger \hc_k \hc_\ell \hc_m + \hc_j \hc_k^\dagger \hc_\ell \hc_m   + \hc_j \hc_k \hc_\ell^\dagger \hc_m + \hc_j \hc_k \hc_\ell \hc_m^\dagger)+\text{h.c.}],
\label{eq:Liouvillian_third_quantized}
\end{equation}
which preserves the fermion parity but not the total particle number. In particular, the process in which one fermion turns into three gives rise to operator growth, a structure reminiscent of the quantum breakdown model~\cite{Lian2023}. 

As shown in Sec.~\ref{subsec:diagonalization}, the disorder-free SYK model is diagonalized in the momentum modes $\tilde{\gamma}_{q_m}$ due to the existence of a twisted translational symmetry. To exploit this structure, we switch to the momentum space via
\begin{equation}
    \hc_j=\frac{1}{\sqrt{2n}}\sum_{m=-n+1}^{n}e^{iq_mj} \hf_{q_m}, \quad q_m=\frac{(2m-1)\pi}{2n}.
    \label{eq:fourier_transform}
\end{equation}
Remarkably, in this basis, the Liouvillian takes the compact form,
\begin{equation}
\mathcal{L}^\dagger=\frac{2i}{n} \sum_{m=1}^n  \sum_{\ell=1}^n \cot \left( \frac{q_m}{2} \right) \cot \left( \frac{q_\ell}{2} \right) \mathcal{P}_m  \mathcal{J}_\ell,
\label{eq:liouvillian}
\end{equation}
where 
\begin{align}
   \mathcal{P}_m =\hat{f}_{q_m}^\dagger\hat{f}_{-q_m}^\dagger &+\hat{f}_{-q_m}\hat{f}_{q_m},\  \mathcal{J}_m =\hat{f}_{q_m}^\dagger\hat{f}_{q_m}-\hat{f}_{-q_m}^\dagger\hat{f}_{-q_m}.
\end{align}
Here $\mathcal{P}_m$ creates and annihilates pairs with opposite momenta, while $\mathcal{J}_m$ is diagonal in the particle number basis with eigenvalues $\{0,\pm 1\}$.
Importantly, all $\mathcal{J}_\ell$ and $\mathcal{P}_m$ operators mutually commute. In particular, the operator space decomposes into $3^n$ invariant sectors labeled by the eigenvalues of $\mathcal{J}_m$, $\bm{J} = (J_1, \cdots, J_n)$, with $J_m = 0, \pm 1$. 
Physically, $J_m = \pm 1$ indicates that exactly one of $\hf^\dagger_{q_m}$ and $\hf^\dagger_{-q_m}$ is occupied, and the pairing operator $\mathcal{P}_m$ vanishes on this sector. Conversely, $J_m = 0$ implies that the momentum sector contains both the empty and doubly occupied states $\hf_{q_m}^\dagger \hf_{-q_m}^\dagger \ket{0}$, between which $\mathcal{P}_m$ induces coherent transitions. Therefore, for a fixed $\bm{J}$, the Liouvillian reduces to a sum of independent two-level generators acting on the momentum sectors with $J_m = 0$, 
\begin{equation}
 \mathcal L^{\dagger}_m(\bm J)=\frac{2 i\alpha(\bm J)\cot\frac{q_m}{2}}{n}
 \begin{pmatrix}0&1\\1&0\end{pmatrix}.
 \label{eq:block}
\end{equation}
with $\alpha(\bm J)=\sum_\ell J_\ell \cot\frac{q_\ell}{2}$. 

Given this structure, we can exactly solve the operator dynamics of the disorder-free SYK model. 
We consider the dynamics initialized from a single Majorana Fourier mode $\tilde{\gamma}_{q_m}^\dagger$. Following the third quantization formalism, this initial state is represented by $\ket{\psi_m(0)} = \hf_{q_m}^\dagger \ket{0}$ (up to an overall constant). Using the block diagonal structure of $\mathcal{L}^\dagger$, the exact solution follows:
\begin{align}
    \ket{\psi_m (t)} &= \hf_{q_m}^\dagger \prod_{\ell \ne m} \left(\cos \phi_{m \ell}+i\sin \phi_{m \ell} \hat{f}_{q_\ell}^\dagger\hat{f}_{-q_\ell}^\dagger \right) \ket{0},\label{eq:momentum_mode_evo}\\
    \phi_{m \ell}(t) &= \frac{2t}{n} \cot \left( \frac{q_m}{2}\right) \cot \left(\frac{q_\ell}{2} \right).
\end{align}
Eq.~\eqref{eq:momentum_mode_evo} reveals a clear pattern for the momentum-resolved operator dynamics: the initial root momentum mode remains occupied throughout the evolution, whereas all other momentum sectors undergo coherent oscillations between empty and doubly occupied states, as depicted in Fig.~\ref{fig:bandwidth_scaling}(a). Consequently, the initial single-Majorana operator becomes dressed by pairs of opposite-momentum excitations, generating a superposition of Majorana strings with increasing length.
The frequencies of the oscillations are determined by products of the single-particle dispersions.

Furthermore, the operator evolution initialized from a local Majorana operator $\gamma_j$ can be easily obtained by superposing the exact momentum-resolved solution in Eq.~\eqref{eq:momentum_mode_evo}, with the detailed expression presented in App.~\ref{app:operator_growth}.

\subsection{Emergent Poisson process in operator growth}
\label{subsec:OSMGF}

With the exact solution, we now systematically characterize the operator growth of the system. For simplicity, we focus primarily on momentum-resolved initial operators, with the discussion of local initial operators postponed to App.~\ref{app:operator_growth}. Remarkably, we find that the operator growth follows an emergent Poisson process. To fully characterize the operator size statistics, we introduce the operator size moment generating function (OSMGF). The factorized structure of the exact operator evolution enables us to derive a closed-form expression for the OSMGF and demonstrate that it exhibits universal exponential relaxation in the thermodynamic limit, with a decay rate controlled by the single-particle dispersion.

In the third quantization formalism, the operator size of Majorana strings is naturally identified with the total occupation number of the auxiliary fermions. 
For an initial momentum-resolved operator $\tilde{\gamma}_{q_m}^\dagger$, the evolved operator has non-zero weight only on odd sizes, as a consequence of fermion-parity conservation. More specifically, the factorized form of the exact operator evolution allows us to express the operator size explicitly.
To rigorously characterize the full size statistics, we thereby introduce the OSMGF~\cite{hosur2016,Qi2019},
\begin{equation}
    Z_\mu(t; q_m) = \mathbb{E}\!\left[e^{-\mu S} \right] = \bra{\psi_m(t)} e^{-\mu S} \ket{\psi_m(t)},
    \label{eq:OSMGF}
\end{equation}
where $S$ denotes the operator size of Majorana strings. The OSMGF encodes the full size distribution and generates moments of arbitrary order through derivatives with respect to $\mu$. 
Using the exact momentum-resolved solution in Eq.~\eqref{eq:momentum_mode_evo}, the OSMGF takes the factorized form
\begin{equation}
    Z_\mu(t; q_m) = e^{-\mu} \prod_{\ell \neq m} \left[\cos^2\phi_{m\ell}(t) + e^{-2\mu}\sin^2\phi_{m\ell}(t)\right].
    \label{eq:OSMGF_factorized}
\end{equation}
This factorization directly reflects the independent contributions of the opposite-momentum pairs to operator growth.

\begin{figure}[!htbp]
    \centering
    \includegraphics[width=\textwidth]{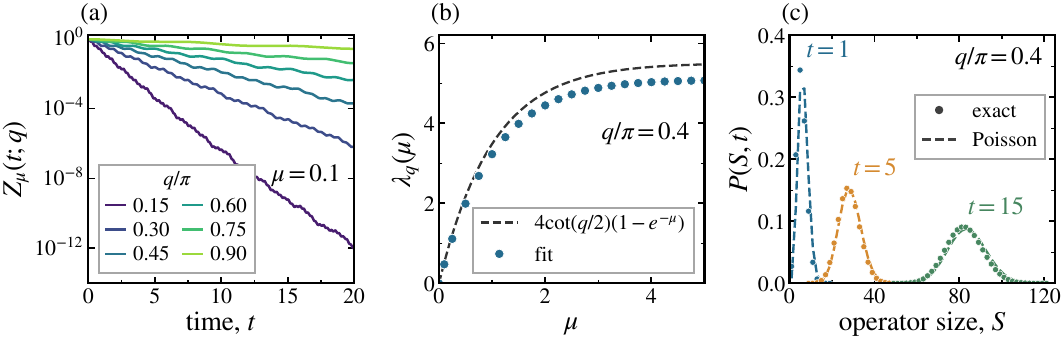}
    \caption{Momentum-resolved operator size moment generating function (OSMGF) of the disorder-free SYK model with $n=1000$. (a) The OSMGF at $\mu = 0.1$ exhibits universal exponential relaxation for different initial momenta $q$, with the decay rate decreasing monotonically with $q$. (b) The fitted decay rates at given $q \sim 0.4 \pi$ gradually saturate to the dispersion-controlled value $4 \cot (q/2)$ as $\mu$ increases, following the trend of the asymptotic analytical prediction in Eq.~\eqref{eq:OSMGF_decay_rate}, shown by the dashed line. (c) The approximated Poisson distribution (shown as dashed lines) captures the exact evolved operator size distribution (solid dots) initialized from a momentum mode $q\sim 0.4\pi$ 
    at different times.}
    \label{fig:MGF}
\end{figure}

We next examine the asymptotic behavior of the OSMGF in the thermodynamic limit. Taking $n \to \infty$ while keeping the root momentum $q_m \to q \in (0, \pi)$ fixed, the OSMGF approaches a universal scaling function of the ``rescaled'' time $x = t \cot(q/2)$. In the late-time regime ($x \gg 1$), a continuum approximation to the logarithm of Eq.~\eqref{eq:OSMGF_factorized} yields
\begin{equation}
    \log Z_\mu(t; q) \simeq -\mu - 4t\cot\!\left(\frac{q}{2}\right)(1 - e^{-\mu}).
    \label{eq:OSMGF_asymp}
\end{equation}
The analytical derivation is detailed in App.~\ref{app:operator_growth}. The predicted exponential relaxation and its momentum- and $\mu$-dependent decay rates are further supported by exact numerical evaluations, showing good agreement with the asymptotic prediction, as illustrated in Fig.~\ref{fig:MGF}. 

Eq.~\eqref{eq:OSMGF_asymp} reveals a universal relaxation structure underlying operator growth in the disorder-free SYK model. In particular, the OSMGF exhibits exponential relaxation with the decay rate,
\begin{equation}
    \lambda_q(\mu) = 4\cot\!\left(\frac{q}{2}\right)(1 - e^{-\mu}).
    \label{eq:OSMGF_decay_rate}
\end{equation}
Interestingly, the relaxation rate factorizes into a momentum-dependent scale set by the single-particle dispersion and a universal modulation factor of $\mu$. Thus, despite the broad hierarchy of dynamical timescales associated with different momentum modes, their operator size statistics exhibit a common relaxation structure.

Remarkably, it is known that the MGF of a Poisson random variable with rate $\lambda$ is given by
\begin{equation}
\mathbb{E}_{n\sim\text{Poisson}(\lambda)}[e^{-\mu n}] = e^{-\lambda (1-e^{-\mu})}.
\end{equation}
We observe that Eq.~\eqref{eq:OSMGF_asymp} has exactly the same form. As the MGF fully encodes the statistics of a random variable, we conclude that the operator size distribution in the late-time regime converges to (verified in Fig.~\ref{fig:MGF}(c))
\begin{equation}
S \approx 1+X, \quad  X\sim \left[\text{Poisson}(4\cot(q/2)t)\mid X \in 2\mathbb{N}_0\right].
\end{equation}
We note that the Poisson distribution can take all non-negative integer values while $S$ has to be odd by construction; to compensate for this fact, we restrict $X$ to even values. Intuitively, this Poisson process reflects the fact that the operator growth is the collective contributions of independently evolving momentum modes, and is a distinct feature arising from the exact solvability of our model.

\subsection{Relaxation dynamics of autocorrelators}
\label{subsec:unitary_autocorr}

Having characterized the full operator-size statistics through the OSMGF, we now turn to the relaxation of autocorrelation functions, which measure the overlap between the time-evolved operator and the initial one.
In particular, we consider both momentum-resolved and local Majorana operators, and examine the asymptotic behavior of their autocorrelators in the thermodynamic limit. As we demonstrate below, these two classes of autocorrelation functions exhibit interesting relaxation behaviors, distinct from usual solvable fermion models: the momentum-resolved autocorrelator displays a universal exponential relaxation with a timescale set by the single-particle dispersion; whereas the local autocorrelator exhibits an algebraic late time decay $\sim 1/t$.
Remarkably, these two signals resemble hydrodynamic transport with dynamical exponent $z=1$ in one spatial dimension, despite the model being all-to-all interacting.

\begin{figure}[!htbp]
    \centering
    \includegraphics[width=\textwidth]{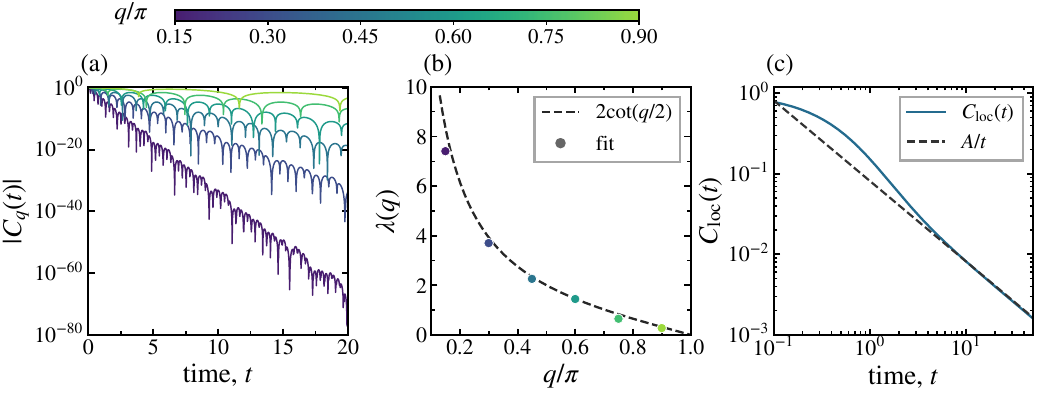}
    \caption{Autocorrelator dynamics of the disorder-free SYK model with $n = 1000$. (a) The momentum-resolved autocorrelators exhibit oscillatory behavior with exponentially decaying envelopes for different initial momenta $q$. Points with zero $|C_q(t)|$ values are omitted for clarity. (b) The numerically extracted decay rates $\lambda$ show good agreement with the asymptotic analytical prediction $2\cot (q/2)$, presented by the dashed line. (c) In contrast, the local autocorrelator follows a power-law late time relaxation, with the $1/t$ scaling indicated by the dashed line.}
    \label{fig:autocorrelator}
\end{figure}

In the operator space, the infinite-temperature autocorrelator is naturally expressed as the overlap between the initial and time-evolved operator states, $C(t) = \langle\psi(0) \ket{\psi(t)}$. 
We first consider the autocorrelator of a single Majorana Fourier mode $\tilde{\gamma}_{q_m}^\dagger$. Following Eq.~\eqref{eq:momentum_mode_evo}, this momentum-resolved autocorrelator reads, 
\begin{equation}
    C_{q_m}(t) = \bra{\psi_m(0)} \psi_m(t) \rangle = \prod_{\ell \ne m} \cos\left(\phi_{m \ell}(t)\right).
    \label{eq:momentum_autocorr}
\end{equation}
As shown in Fig.~\ref{fig:autocorrelator}, the momentum-resolved autocorrelators showcase coherent oscillations modulated by a decaying envelope. Remarkably, this envelope follows a universal exponential relaxation at late times in the thermodynamic limit, with the decay rate $\lambda = 2\cot (q/2)$. More explicitly, the autocorrelator asymptotically behaves as,
\begin{equation}
    |C_{q}(t)| \sim e^{-2\cot (q/2) t}, \qquad n \to \infty. 
    \label{eq:momentum_autocorr_asym}
\end{equation}
The analytical derivation is detailed in App.~\ref{app:autocorr}. Notably, the exponent $2\cot(q/2)$ is directly descended from the single-particle dispersion of $H_2$, revealing the same dispersion-controlled relaxation scale identified in the OSMGF analysis. We also emphasize that the exponential relaxation relies critically on the singular nature of the dispersion and is absent when the dispersion is replaced by a bounded function with an $O(1)$ width. 
The predicted exponential relaxation is further supported by exact numerical evaluations of Eq.~\eqref{eq:momentum_autocorr}. By extracting the decay rate for different momenta $q$, we find excellent agreement with the analytical prediction $\lambda = 2\cot(q/2)$, as illustrated in Fig.~\ref{fig:autocorrelator}. 

We next turn to the autocorrelators of a single local Majorana operator $\gamma_j$, $C_\mathrm{loc}(t) = \bra{\gamma_j} \gamma_j(t) \rangle$. As illustrated above, this local Majorana can be expressed as an equal-weight superposition of momentum modes. Consequently, its autocorrelator is obtained by averaging over the momentum-resolved contributions,
\begin{equation}
    C_\mathrm{loc}(t) = \frac{1}{2n} \sum_{q} C_{q} (t),
    \label{eq:autocorr_relation}
\end{equation}
which is independent of the Majorana label $j$ due to the twisted translational symmetry. 

In contrast to the exponential relaxation of individual momentum modes, the local Majorana autocorrelator exhibits an algebraic late-time decay in the thermodynamic limit,
\begin{equation}
    C_\mathrm{loc}(t) \sim  \frac{1}{t}.
    \label{eq:local_autocorr_asym}
\end{equation}
This scaling can be na\"ively understood from Eq.~\eqref{eq:momentum_autocorr_asym} as
\begin{equation}
C_\text{loc}(t) \sim \int_0^{\pi} e^{-2\cot(q/2)t}\mathrm dq \sim \int_0^{\pi} e^{-(\pi-q)t}\mathrm dq \sim \frac{1}{t}.
\end{equation}
The second approximation comes from the intuition that the integral at large $t$ is dominated by regimes where the relaxation rate $\lambda = 2\cot (q/2)$ is small, near $q=\pi$. 
We emphasize that this derivation is not rigorous: in fact, it fails to produce the correct coefficient in front of $1/t$, as $C_q(t)$ for the slowest $q$-modes will not fully converge to the asymptotics of Eq.~\eqref{eq:momentum_autocorr_asym} until $O(n)$ time. A full derivation with the exact coefficient will be given in Sec.~\ref{sec:stochastic_CFT} and App.~\ref{app:autocorr}.

Remarkably, this behavior is reminiscent of the relaxation of autocorrelation functions in a 1d system with dynamical exponent $z=1$, where real-space autocorrelation generally decays as $C_\text{loc}(t) \sim t^{-1/z}$. In fact, near the $\pi$ point in momentum space, we have $|C_q(t)|\sim \exp(-(\pi-q)t)$, which explicitly gives $z=1$ if we consider $\pi-q$ as the ``momentum''. However, our system is also different from the usual $z=1$ 1d systems where particles undergo ballistic transport. On one hand, our system is intrinsically nonlocal; on the other hand, $|C_q(t)|$ does not decay in ballistic systems. In the next Section (Sec.~\ref{sec:stochastic_CFT}), we will reveal the origin of this dynamical exponent via the construction of an effective theory.

\subsection{Diffusive picture in dissipative systems}
\label{subsec:diffusive_autocorr}

We can also extend the preceding analysis of autocorrelators to the dissipative systems and observe how the relaxation dynamics of the disorder-free SYK model are altered by dissipation. We consider the following set of jump operators $L_j = \sqrt{\Gamma} \Pi \gamma_j$, where $\Gamma$ stands for the dissipation strength and $\Pi$ is the fermion parity operator, which is usually introduced to avoid certain pathologies caused by a single-Majorana jump operator~\cite{Bravyi2005,Kawabata2023,Liu2024}. The operator evolution with dissipation is generated by the Lindbladian superoperator~\cite{Belavin1969,Lindblad1976,Gorini1976,Breuer2002,Manzano2020},
\begin{equation}
\mathcal{L}^\dagger = i [H, \bullet] + \sum_i \left(L_i^\dagger \bullet L_i - \frac{1}{2} \{L_i^\dagger L_i, \bullet\} \right).
    \label{eq:Liouvillian_dissipation}
\end{equation}
In the third quantization representation, the dissipator term takes a rather simple form $\mathcal{D} = -2 \Gamma \mathcal{N}$, where $\mathcal{N}$ is exactly the auxiliary fermion occupation number. Consequently, each Majorana string experiences a dissipation proportional to its size. Therefore, dissipation preferably suppresses larger operators, competing with the coherent operator growth generated by $H$. As we show below, this competition qualitatively modifies the late-time relaxation dynamics and alters the effective dynamical exponent.

Notably, this model remains exactly solvable even in the presence of dissipation because the operators $\mathcal{J}_m$ also commute with $\mathcal{N}$ (see details in App.~\ref{app:dissipative_autocorr})~\cite{Ozaki2026}. We can obtain the dissipative momentum-resolved autocorrelators as,
\begin{equation}
    C_{q_m}(t) = e^{-2 \Gamma t} \prod_{\ell \ne m} e^{-2\Gamma t} \left( \cosh \Phi_{m \ell} + \frac{\Gamma}{\omega_{m \ell}} \sinh \Phi_{m \ell} \right)
\end{equation}
where
\begin{equation}
    \Phi_{m \ell} = 2 \omega_{m \ell} t, \quad \omega_{m \ell} = \sqrt{\Gamma^2 - \left(\frac{1}{n}\cot \frac{q_m}{2} \cot \frac{q_\ell}{2} \right)^2}.
\end{equation}

The competition between coherent interactions and dissipation gives rise to two distinct dynamical regimes: the underdamped regime ($\omega_{m \ell}$ is purely imaginary), where the corresponding sector follows coherent oscillations between the empty and doubly occupied states; and the overdamped one ($\omega_{m \ell}$ is real), where the oscillations are suppressed and the dynamics become purely relaxational. 
In the thermodynamic limit, the broad scale of the single-particle dispersion enables the coexistence of underdamped and overdamped modes for any $O(1)$ $\Gamma$. Intuitively, momentum sectors associated with the 
``fast'' modes tend to retain in the underdamped region, whereas those ``slow'' modes become overdamped.
We will see that the overdamped slow relaxational modes qualitatively modify the long-time behavior of the autocorrelators.

To characterize the late-time dynamics, we focus on the momentum modes near $q=\pi$, corresponding to the slowest modes in the system. In this regime, most momentum sectors are overdamped, with their leading exponential decay rates given by $2(\Gamma - \mathrm{Re}\left[\omega_{m \ell} \right])$. The asymptotic behavior of the momentum-resolved autocorrelator near $q=\pi$ is therefore determined by the collective relaxation of these sectors,
\begin{equation}
    C_q(t) \sim e^{-2\Gamma t} \exp\left( -\frac{(\pi - q)^2}{2\Gamma}t\right).
    \label{eq:momentum_dissipative_autocorr_asym}
\end{equation}
Interestingly, the decay rate showcases a quadratic dependence near the $\pi$-mode, in contrast to the linear dependence as established in the unitary case. This modifies the dynamical exponent to $z=2$.

\begin{figure}[!htbp]
    \centering
    \includegraphics[width=\textwidth]{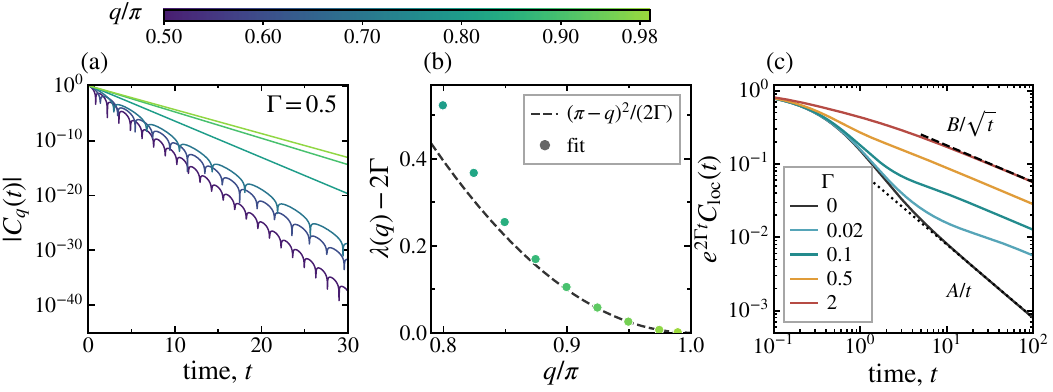}
    \caption{Dissipative autocorrelator dynamics of the disorder-free SYK model with $n=1000$. (a) Momentum-resolved autocorrelators at dissipation strength $\Gamma = 0.5$ exhibit a crossover from oscillatory, underdamped relaxation to steady, overdamped decay as the initial momentum $q$ approaches $\pi$. (b) The exponential decay rates extracted from the overdamped modes at $\Gamma = 0.5$. The dashed line presents the analytical prediction near $q=\pi$. (c) Local autocorrelators (multiplied by $e^{2\Gamma t}$) showcase a crossover at late times, from the unitary $1/t$ relaxation to a $1/\sqrt{t}$ scaling in the presence of dissipation. The dotted and dashed lines present the $1/t$ and $1/\sqrt{t}$ scalings, respectively. }
    \label{fig:dissipative_autocorr}
\end{figure}

The change in the slow relaxation rate dependence has a direct consequence for the autocorrelator of a local Majorana operator. As in the unitary case, the local autocorrelator is obtained by averaging over the momentum-resolved contributions. In the thermodynamic limit and at late times, the dominant contribution to the local autocorrelator comes from the slowly relaxing modes near $q=\pi$, yielding, 
\begin{equation}
    C_{\mathrm{loc}} \sim e^{-2\Gamma t} \sqrt{\frac{\Gamma}{t}}. 
    \label{eq:local_dissipative_autocorr_asym}
\end{equation}
Therefore, the real-space autocorrelator shows a power-law decay with exponent $1/2$, in addition to an overall exponential factor. This behavior differs qualitatively from the $1/t$ decay found in the unitary model, and resembles diffusive hydrodynamics in 1d~\cite{gopalakrishnan2018}. 
The analytical derivations of Eq.~\eqref{eq:momentum_dissipative_autocorr_asym} and Eq.~\eqref{eq:local_dissipative_autocorr_asym} can be found in App.~\ref{app:dissipative_autocorr}, and both asymptotic predictions are further supported by exact numerical simulations, as shown in Fig.~\ref{fig:dissipative_autocorr}. 

\section{Effective Stochastic Conformal Field Theory}
\label{sec:stochastic_CFT}

The computation of the autocorrelation functions above strongly suggests that the system possesses ballistic particle-like features, which become diffusive as dissipation is added. In this Section, we develop an effective theory to explain these features. We re-derive the expressions of the autocorrelation functions using a mean-field picture, giving rise to an effective stochastic conformal field theory (CFT)~\cite{Bernard2017}. The ballistic and diffusive behaviors follow naturally from this effective theory.

\begin{figure}[!htbp]
    \centering
    \includegraphics[width=\textwidth]{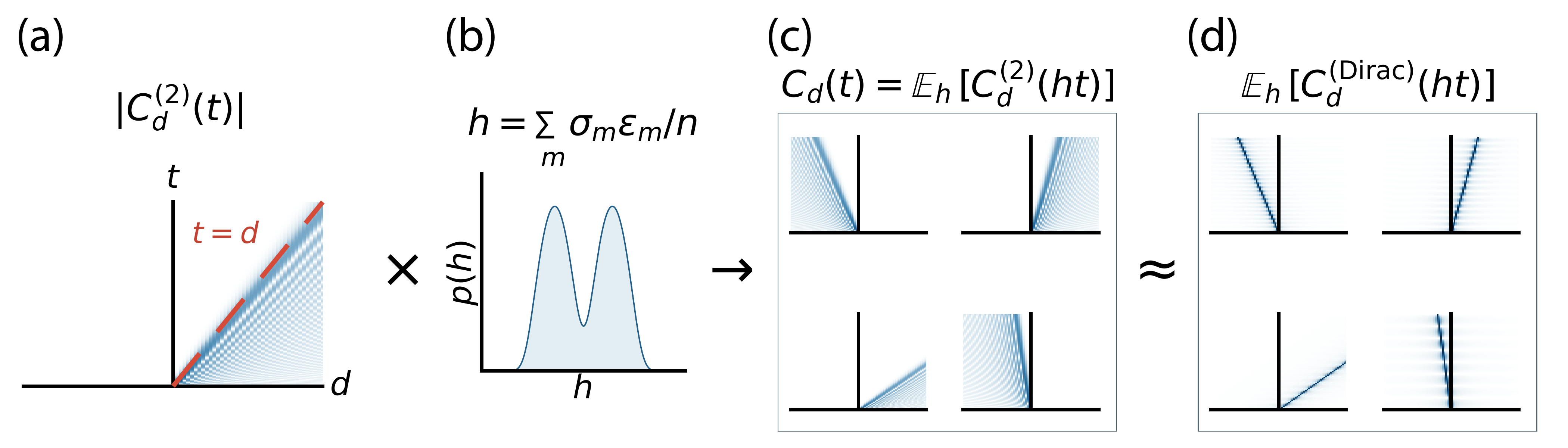}
    \caption{Illustration of the emergence of a stochastic CFT. (a) The correlator of the free fermion model $H_2$ has a chiral structure where the group velocity is lower bounded by $v\geq 1$. (b) In the dynamics of $H$, $H_2$ becomes dressed by a random field $h$ corresponding to the mean energy of all the momentum modes. (c) The correlator $C_d(t)$ for $H$ can be expressed as the $H_2$-correlator with energy rescaled by $h$, averaged over random choices of $h$. (d) Under the average, the main contribution to $C_d(t)$ comes from components where $d\approx ht$, enabling us to replace the underlying free model $H_2$ by a Dirac fermion.}
    \label{fig:cft}
\end{figure}

Before investigating the dynamics of $H$, we briefly discuss the dynamics of the free-fermion model $H_2 = \sum_{m=1}^n \epsilon_m (1-2\tilde{\gamma}_{q_m}^\dagger \tilde\gamma_{q_m})$. The momentum-resolved autocorrelation function can be evaluated straightforwardly as
\begin{equation}
C_{q_m}^{(2)}(t) =\frac{1}{2^{n-1}}\Tr \left[\tilde\gamma_{q_m}(t)\tilde\gamma_{q_m}^\dagger \right] = e^{2i\epsilon_{m} t}.
\end{equation}
This is the same as $\langle \psi(0)|\psi(t)\rangle$ in the third-quantization formulation.
The Fourier transform gives the real-space autocorrelation,
\begin{equation}
C_d^{(2)}(t)=\frac{1}{2^n}\mathrm{Tr}[\gamma_{j+d}(t) \gamma_{j}] = \frac{1}{n}\mathrm{Re} \sum_{m=1}^n e^{iq_m d} C_{q_m}^{(2)}(t).
\end{equation}
In the continuum limit, this becomes
\begin{align}
C_d^{(2)}(t) &\to \mathrm{Re}\int_0^\pi \frac{\mathrm dq}{\pi} e^{i[qd+ 2\cot(q/2) t]} \label{eq:Cd-momentum-space} \\
&= \int_{-\infty}^{+\infty} \frac{1}{\pi} \frac{\mathrm d\epsilon}{1+\epsilon^2} e^{i[(\pi-2\arctan\epsilon)d+2\epsilon t]}. \label{eq:Cd-real-space}
\end{align}
From Eq.~\eqref{eq:Cd-momentum-space}, we see that the particle travels ballistically, with group velocity at momentum $q$ given by $v_q = \frac{1}{\sin^2(q/2)}$. 
As shown in Fig.~\ref{fig:cft}(a), this particle is chiral and has unbounded velocity $v_q \in [1, \infty)$, which results from the nonlocal nature of $H_2$. 
The real-space autocorrelator, however, corresponds to a $v=0$ worldline and lies outside of the ``lightcone'' of the ballistic particle.  From Eq.~\eqref{eq:Cd-real-space}, we see that $C_\text{loc}^{(2)}(t) \sim e^{-2t}$ experiences an exponential decay.

We now return to the interacting model $H$. As $H$ is also diagonal in the eigenbasis $|\boldsymbol{\sigma}\rangle$ (see Eq.~\eqref{eq:energies}), we can express the momentum-space autocorrelator as
\begin{equation}
C_{q_m}(t) = \frac{1}{2^{n-1}}\sum_{\substack{\hat{\boldsymbol{\sigma}}}} e^{i\left(E_{(\hat{\boldsymbol{\sigma}},\sigma_m=+1)}-E_{(\hat{\boldsymbol{\sigma}},\sigma_m=-1)}\right)t}. \label{eq:Cqm-as-hat-sigma-sum}
\end{equation}
We have used $\hat{\boldsymbol{\sigma}}$ to denote the configurations of $\{\sigma_{m^\prime}\}_{m^\prime \neq m}$. Let $\epsilon_{\boldsymbol{\sigma}} = \sum_m \epsilon_m \sigma_m$ and $\epsilon_{\hat{\boldsymbol{\sigma}}} = \allowbreak \sum_{m^\prime\neq m} \epsilon_{m^\prime} \hat\sigma_{m^\prime}$. It follows that
\begin{equation}
C_{q_m}(t) = \frac{1}{2^{n-1}}\sum_{\substack{\hat{\boldsymbol{\sigma}}}} \exp\left({2i\frac{\epsilon_{\hat{\boldsymbol{\sigma}}}}{n}\epsilon_{m} t}\right). \label{eq:Cqm-as-effective-field-times-single-particle}
\end{equation}
We see that all the other modes interact with the dynamics of the $q_m$ mode exactly via a mean-field variable $\epsilon_{\hat{\boldsymbol{\sigma}}}/n$. If we fix $q_m$ around a given $q$ value and take $n\to\infty$, the quantity $\epsilon_{\hat{\boldsymbol{\sigma}}}/n$ will converge in distribution to a random variable $h$ (see App.~\ref{app:mean-field} for derivation). As a result, we can write
\begin{equation}
C_q(t) = \mathbb{E}_h \exp\left(2ih\epsilon_q t\right) = \mathbb{E}_h C_q^{(2)}(ht).
\end{equation}
We also have $C_d(t) = \mathbb{E}_h C_d^{(2)}(ht)$, as illustrated in Fig.~\ref{fig:cft}(c). That is, for any fixed $h$, the correlator has the exact same form as in the $H_2$ case, with the dispersion scaled by the field $h$ (which can be positive or negative).

We further show that this fluctuating field $h$ effectively linearizes the dispersion of $H_2$ near $q=\pi$. Even though the real-space autocorrelator of $H_2$ is qualitatively distinct from that of a Dirac fermion, the corresponding autocorrelation functions of $H$ can be reproduced by an effective stochastic CFT with dispersion $\tilde \epsilon_q = h(\pi-q)/2$ (see Fig.~\ref{fig:cft}(d)). To see this, define the characteristic function $\phi_h(x) = \mathbb{E}_h \exp(ihx) = \int e^{ihx}p(h)\mathrm dh$. It can be shown (see App.~\ref{app:mean-field}) that $\phi_h(x)$ is real, even, and $\phi_h(x) \sim e^{-|x|}$ when $|x|\gg 1$. The real-space autocorrelation function can then be written as
\begin{align}
C_d(t) & =\int_{-\pi}^{\pi} \frac{\mathrm dq}{2\pi}e^{iqd}\phi_h(2\epsilon_q t) \nonumber \\
& = \int_{-\infty}^{+\infty}  e^{iq(\epsilon)d} \phi_h(2\epsilon t) \rho(\epsilon)\mathrm d\epsilon.
\end{align}
We have explicitly denoted $\rho(\epsilon)=\frac{1}{\pi}\frac{1}{1+\epsilon^2}$ as the density of states and $q(\epsilon)=\pi-2\arctan\epsilon$ as the inversion of the dispersion relation. Notably, due to the asymptotic behavior of $\phi_h(2\epsilon t)$, the leading contributions to the integral exist in the regime where $|\epsilon|\lesssim \frac{1}{t}$. Therefore, we can linearize $q(\epsilon)$ and $\rho(\epsilon)$ near $\epsilon=0$ with an error on the order of $t^{-2}$. The linearized versions, $\tilde q(\epsilon) = \pi-2\epsilon$ and $\tilde \rho(\epsilon) = \frac{1}{\pi}$, give that
\begin{align}
C_d(t)  & \approx \int_{-\infty}^{+\infty} e^{iqd} \phi_h((\pi-q) t)\frac{\mathrm dq}{2\pi} \nonumber \\
& = \int p(h)\mathrm dh \int_{-\infty}^{+\infty} \frac{\mathrm dq}{2\pi} e^{iqd+ih(\pi-q)t}. \label{eq:Cdt-as-ph-integral}
\end{align}
For any fixed $h$, this corresponds to the correlator of a Dirac fermion. Therefore, the long-time behavior of the real-space autocorrelator is the same, up to leading order, as an effective chiral conformal Hamiltonian with $H=\int h(q-\pi) c_q^\dagger c_q \mathrm dq$, with $h$ being random. We call this a stochastic CFT. In particular, completing the integral over $q$ in Eq.~\eqref{eq:Cdt-as-ph-integral} gives $C_d(t) \approx (-1)^d\frac{p(d/t)}{t}$. This reproduces the $1/t$ scaling of the local autocorrelation function; in fact, it shows that the correlation functions on arbitrary worldlines all follow $C_{vt}(t) \sim 1/t$.

This effective theory carries on to the dissipative case. We first notice that the jump operators can be transformed into momentum space as $L_{m,-}=\sqrt{2\Gamma} \Pi \tilde\gamma_{q_m}$ and $L_{m,+}=\sqrt{2\Gamma} \Pi \tilde{\gamma}_{q_m}^\dagger$. Further, we rewrite
\begin{equation}
C_{q_m}(t) = \frac{1}{2^{n-1}}\sum_{\hat{\boldsymbol{\sigma}}} \Tr \left\{ \tilde{\gamma}_{q_m} e^{\mathcal{L}t}[|\hat{\boldsymbol{\sigma}},\sigma_m=-1\rangle \langle \hat{\boldsymbol{\sigma}},\sigma_m=+1|] \right\}.
\end{equation}
Note that $\cal L$ is the Lindbladian in the Schr\"odinger picture. The action of the Lindbladian on $|\hat{\boldsymbol{\sigma}},\sigma_m=-1\rangle \langle \hat{\boldsymbol{\sigma}},\sigma_m=+1|$ can be divided into three parts. The coherent part gives the same phase factor as in Eq.~\eqref{eq:Cqm-as-effective-field-times-single-particle}. The jump operators on mode $m$ give a uniform decay, while those on other $m^\prime \neq m$ modes would flip the corresponding sign in $\hat{\boldsymbol{\sigma}}$. Therefore, up to an overall decay, the autocorrelation function can still be seen as that of $H_2$ modulated by a mean field; however, as the signs in $\hat{\boldsymbol{\sigma}}$ can flip, the mean field is now fluctuating in time. Let $\hat{\boldsymbol{\sigma}}(t)$ track the random flips of the non-$m$ signs and define $h(t) = \epsilon_{\hat{\boldsymbol{\sigma}}(t)}/n$, then we have
\begin{equation}
C_q(t) = e^{-2\Gamma t} \mathbb{E}_{\hat{\boldsymbol{\sigma}}(t)} \exp\left(2i\epsilon_q \int_0^th(\tau)\mathrm d\tau \right).
\end{equation}
We can similarly demonstrate that the dispersion in $H_2$ can be linearized at the level of real-space autocorrelation functions. Therefore, up to an overall exponential decay factor, the system is effectively described by a similar conformal field theory $H(t)=\int h(t)(q-\pi) c_q^\dagger c_q \mathrm dq$ with a time-dependent random field $h(t)$. The field $h(t)$ has zero mean and correlation
\begin{equation}
\mathbb{E}[h(t)h(t^\prime)] = 2 e^{-4\Gamma |t-t^\prime|}.
\end{equation}
This implies that for $t \gg 1/\Gamma$, one has
\begin{equation}
\mathbb{E}\left[\left(\int_0^t h(\tau)\mathrm d\tau\right)^2\right] \sim \frac{t}{\Gamma}.
\end{equation}
This resembles a random walk process and explains the $1/\sqrt{t}$ real-space autocorrelator intuitively. A rigorous derivation will be given in App.~\ref{app:mean-field}, and the results are identical to those in App.~\ref{app:dissipative_autocorr}.

\section{Conclusion}
\label{sec:conclusion}

In this work, we have systematically investigated the spectral properties and operator dynamics of the disorder-free SYK model, revealing rich dynamical behavior despite its free fermion-like exact solvability.
The singular single-particle dispersion plays a central role throughout our analysis, giving rise to unconventional scalings of the many-body spectral properties while governing the relaxation dynamics manifested in both the OSMGF and momentum-resolved autocorrelators.
Several intriguing structures emerge from the operator dynamics: from the perspective of operator growth, we uncovered an emergent Poisson-like process in the asymptotic operator size statistics. From the perspective of autocorrelator relaxation, the model exhibits hydrodynamic-like behavior despite the absence of spatial locality: momentum-resolved autocorrelators display exponential relaxation, whereas local Majorana autocorrelators exhibit power-law decay reminiscent of ballistic transport, which crosses over to diffusive-like behavior in the presence of dissipation. We trace these unusual relaxation dynamics to the emergence of an effective 1d stochastic conformal field theory. This reduction is particularly surprising given the all-to-all nature of the interactions in this model.

Our results raise several interesting questions for future investigation. A natural direction is to explore the robustness of these relaxation phenomena in other interacting many-body systems, specifically those with long-range interactions~\cite{defenu2024,Guo2020,xu2020sparse,garcia2021sparse,chen2019finite,colmenarez2020lieb}, and to understand how the operators evolve at finite temperature~\cite{Qi2019,lucas2019operator,green2022experimental}. 
The disorder-free SYK model possesses several distinctive features: it is an all-to-all interacting system with a singular single-particle dispersion that generates a broad hierarchy of dynamical timescales, while its exact solvability stems from the representation of its Hamiltonian as the square of a quadratic operator.
Therefore, one may ask to what extent the observed phenomena are generic to all-to-all interacting systems, or instead rely on the singular dispersion and the special solvable structure.
Clarifying the respective roles of these features may also shed light on the connections and distinctions between the disorder-free SYK model and its conventional random counterpart.
Finally, we could also extend the present framework to higher-order $2q$-body interactions~\cite{Fukai2026}, in analogy with the generalized random SYK models, which may offer further insight into the interplay between interaction structure, exact solvability, and emergent universal dynamics.

\section*{Acknowledgements}
We thank Nicholas O'Dea, Sarang Gopalakrishnan and J. Alexander Jacoby for insightful discussions. 

\paragraph{Funding information}
H.Y. acknowledges the financial support from Japan Society for the Promotion of Science (JSPS) through the Overseas Research Fellowship, and JSPS KAKENHI Grant No.\ 26K17059. This work is supported by a Simons Investigator Grant from the Simons Foundation (Award No. 566116). 

\begin{appendix}
\numberwithin{equation}{section}

\section{Details of Symmetry and Diagonalization}
\label{app:symmetry}

In this Appendix, we give a detailed derivation of the symmetry and diagonalization of the disorder-free SYK Hamiltonian.

We inspect the symmetry of the Hamiltonian
\begin{align}
H= -\frac{1}{n}\sum_{1\leq j<k<\ell<r\leq 2n} \gamma_j \gamma_k \gamma_\ell \gamma_r.
\end{align}
Write
\begin{equation}
H_2 = i \sum_{1\leq j < k \leq 2n} s_{jk} \gamma_j \gamma_k,
\end{equation}
where
\begin{equation}
s_{jk} = \begin{cases}
+1, & j<k; \\
-1, & j > k; \\
0, & j=k.
\end{cases}
\end{equation}
We have that $H = \frac{H_2^2}{2n} - (n-1/2)$, so that an operator is a symmetry of $H$ if it renders $H_2\to \pm H_2$.

Consider a generic permutation $\sigma \in S_{2n}$ of the $2n$ Majorana indices. Upon permutation, we have
\begin{equation}
\tilde s_{jk} = s_{\sigma^{-1}(j) \sigma^{-1}(k)}.
\end{equation}
If we require that $\tilde s_{jk} = s_{jk}$ or $\tilde s_{jk} = -s_{jk}$ uniformly, then $\sigma$ must either preserve or invert the order of every pair $(j,k)$. This leaves only the identity operation and the spatial reflection $\mathcal{M}:\sigma(j) = 2n+1-j$, respectively.

More generally, we notice that flipping the sign of individual Majoranas $\gamma_j\to -\gamma_j$ preserves the Majorana algebra. Therefore, we can combine a permutation with $\gamma_j \to \epsilon_j \gamma_j$ where $\epsilon_j=\pm 1$ can be chosen independently for each $j$. This would give
\begin{equation}
\tilde s_{\sigma(j) \sigma(k)} = \epsilon_j \epsilon_k s_{jk}.
\end{equation}
The consistency condition $\tilde s = s$ then demands
\begin{equation}
s_{\sigma(j)\sigma(k)} = \epsilon_j \epsilon_k s_{jk}. \label{eq:e-and-epsilon-consistency}
\end{equation}
We have omitted the $\tilde s = -s$ case, since that can be obtained by composing a plus-sign case symmetry with spatial reflection.

Define $R=\{ 1 \leq j \leq 2n | \epsilon_j=-1\}$. The condition then says
\begin{equation}
\sigma\text{ inverts the order of }j\text{ and }k \iff |\{j,k\}\cap R| = 1.
\end{equation}
We first prove the following property: there cannot exist $j<k<\ell$ such that $\{j,\ell\} \subset R$ and $k\notin R$. In fact, suppose such a triplet exists, the condition requires that $\sigma(\ell)<\sigma(k)<\sigma(j)$ from the $(j,k)$ and $(k,\ell)$ pairs, but $\sigma(j)<\sigma(\ell)$ for the $(j,\ell)$ pair, which is a contradiction. By an identical argument, no $j<k<\ell$ can have $\{j,\ell\} \subseteq R^c$ and $k\in R$ either. Therefore, $R$ must be either $[1,k]$ or $[k,2n]$ for some $1\leq k \leq 2n$, and $\sigma$ has to be the exchange of the two intervals $R$ and $R^c$.  We find that all such operators can be generated by the following generator:
\begin{equation}
\mathcal{T} = ( \sigma:j\to j+1\mod 2n, R=\{2n\}).
\end{equation}
Namely, this symmetry does
\begin{equation}
\mathcal{T}[\gamma_j] = \begin{cases}
\gamma_{j+1},\quad j < 2n; \\
-\gamma_1,\quad j=2n.
\end{cases}
\end{equation}

Using this symmetry, it is then straightforward to diagonalize $H_2$. The symmetry $\mathcal{T}$ is the translation symmetry on a length-$2n$ chain with antiperiodic boundary conditions. Therefore, we can define eigenmodes
\begin{equation}
\tilde \gamma_{q_m} = \frac{1}{2\sqrt{n}} \sum_{j=1}^{2n} e^{-i q_m j} \gamma_j,\quad q_m = \frac{(2m-1)\pi}{2n}\,\,(m=-n+1,\dots,n),
\end{equation}
which satisfy:
\begin{align}
(\tilde \gamma_{q_m})^\dagger & = \tilde \gamma_{-q_m}, \\
\{\tilde \gamma_{q_m},\tilde \gamma_{q_{m^\prime}}^\dagger\} & = \delta_{m,m^\prime}, \label{eq:gamma-m-anti-commutation} \\
\mathcal{T}[\tilde \gamma_{q_m}] & = e^{iq_m} \tilde \gamma_{q_m}, \\
\mathcal{M} [\tilde \gamma_{q_m} ]& = - e^{-iq_m} \tilde \gamma_{-q_m} = -e^{-iq_m} \tilde \gamma_{q_m}^\dagger.
\end{align}
We note that $-q_m = q_{1-m}$. The inverse transform is
\begin{equation}
\gamma_j = \frac{1}{\sqrt{n}} \sum_{m=-n+1}^n e^{iq_m j} \tilde \gamma_{q_m}.
\end{equation}
We see that
\begin{equation}
H_2 = \frac{i}{n}\sum_{m,m^\prime} \tilde \gamma_{q_m} \tilde \gamma_{q_{m^\prime}} \sum_{1\leq j<k \leq 2n} e^{i(q_mj+q_{m^\prime}k)}
\end{equation}
We rewrite this as
\begin{equation}
H_2 = \frac{i}{n}\sum_{m,m^\prime} \tilde \gamma_{q_m} \tilde \gamma_{q_{m^\prime}}^\dagger \sum_{1\leq j<k \leq 2n} e^{i(q_mj-q_{m^\prime}k)}.
\end{equation}
Utilizing Eq.~\eqref{eq:gamma-m-anti-commutation},
\begin{align}
H_2 & = \frac{i}{n} \sum_m \sum_{1\leq j<k \leq 2n} e^{iq_m(j-k)} - \frac{i}{n}\sum_{m,m^\prime}  \tilde\gamma_{q_{m^\prime}}^\dagger \tilde \gamma_{q_m}  \sum_{1\leq j<k \leq 2n} e^{i(q_mj-q_{m^\prime}k)} \nonumber \\
& = - \frac{i}{n}\sum_{m,m^\prime} \tilde \gamma_{q_m}  \tilde\gamma_{q_{m^\prime}}^\dagger   \sum_{1\leq k<j \leq 2n} e^{i(q_m j-q_{m^\prime}k)}.
\end{align}
In the second line we have renamed $m \to 1-m^\prime$, $m^\prime \to 1-m$, and $j\leftrightarrow k$. Therefore,
\begin{equation}
H_2 = \frac{i}{2n}\sum_{m,m^\prime} \tilde \gamma_{q_m} \tilde \gamma_{q_{m^\prime}}^\dagger \sum_{1\leq j,k \leq 2n} s_{jk} e^{i(q_mj-q_{m^\prime}k)}.
\end{equation}
Summing the series,
\begin{multline}
\sum_{1\leq j,k \leq 2n} s_{jk} e^{i(q_mj-q_{m^\prime}k)} = \sum_{1\leq k \leq 2n} e^{-i q_{m^\prime} k} \frac{e^{iq_m} - e^{iq_mk} - e^{iq_m(k+1)} + e^{iq_m(2n+1)}}{1-e^{iq_m}} \\
= - \sum_{1\leq k \leq 2n} e^{i (q_m-q_{m^\prime}) k} \frac{1+e^{iq_m}}{1-e^{iq_m}} = 2n\frac{e^{iq_m}+1}{e^{iq_m}-1} \delta_{m,m^\prime}.
\end{multline}
Further noting that
\begin{equation}
\frac{e^{iq_m}+1}{e^{iq_m}-1} =-i\cot \frac{q_m}{2},
\end{equation}
we arrive at
\begin{equation}
H_2 = \sum_{m=-n+1}^n \cot \frac{q_m}{2} \tilde \gamma_{q_m} \tilde \gamma_{q_m}^\dagger.
\end{equation}
This is explicitly invariant under the translation $\mathcal{T}$. We can further combine the terms for $m$ and $1-m$, it becomes
\begin{equation}
H_2 = \sum_{m=1}^n \cot \frac{q_m}{2} \left(\tilde \gamma_{q_m} \tilde \gamma_{q_m}^\dagger-\tilde \gamma_{q_m}^\dagger \tilde \gamma_{q_m} \right) = \sum_{m=1}^n \cot \frac{q_m}{2} \left(1-2\tilde \gamma_{q_m}^\dagger \tilde \gamma_{q_m} \right).
\end{equation}
This also explicitly shows that $\mathcal{M}[H_2] = -H_2$.

\section{Many-body spectrum: spectral width, variance and free energy}
\label{app:spectrum}

In this Appendix, we give the detailed computations for the scalings of the many-body spectrum in our model.

Define
\begin{equation}
\epsilon_{\boldsymbol{\sigma}} = \sum_{m=1}^n \epsilon_m \sigma_m.
\end{equation}
It follows that $E_{\boldsymbol{\sigma}} = \frac{1}{2n} \epsilon_{\boldsymbol{\sigma}}^2 -n +\frac{1}{2}$. Therefore, to discuss properties of $E_{\boldsymbol{\sigma}}$, it suffices to discuss $\epsilon_{\boldsymbol{\sigma}}$.

To get the maximal $\epsilon_{\boldsymbol{\sigma}}$, set all $\sigma_m=+1$, which gives
\begin{equation}
\max \epsilon = \sum_{m=1}^n \cot\frac{q_m}{2}.
\end{equation}
Near $m=0$, one has $\cot\frac{q_m}{2} \approx \frac{2}{q_m} \sim \frac{n}{2m-1}$. As a result,
\begin{equation}
\max\epsilon \sim \sum_{m=1}^n \frac{n}{2m-1} \sim n\log n.
\end{equation}
Therefore, $E_{\max} \sim n(\log n)^2$.

Importantly, one can show that in the $n\to \infty$ limit, $\epsilon_{\boldsymbol{\sigma}}/n$ converges in distribution to a random variable (see App.~\ref{app:mean-field}) with finite moments. Note that this is a consequence of the unboundedness of the dispersion: if the dispersion is bounded, the central limit theorem (CLT) implies that $\frac{1}{\sqrt{n}}\sum_m \epsilon_m \sigma_m$ should converge to a Gaussian distribution. Here, the scaling differs by a factor of $\frac{1}{\sqrt{n}}$, and the resulting distribution is not Gaussian. As a result of $\epsilon_{\boldsymbol{\sigma}}$ being $O(n)$, we get that $\langle H^2\rangle = O(n^2)$. (More generally, $\langle H^{2k}\rangle = O(n^{2k})$.) In particular, $E_{\max} / \sqrt{\langle H^2\rangle} = O\left((\log n)^2\right)$.

We now turn to the scaling of the free energy. At inverse temperature $\beta = 1/T$, the canonical partition function is given by,
\begin{equation}
    Z (\beta) = \sum_{\bm{\sigma}} e^{-\beta E_{\bm{\sigma}}} = 2^n e^{\beta(n-\frac{1}{2})} \mathbb{E}_{\bm{\sigma}} \left[ e^{-\frac{\beta}{2n}\epsilon_{\bm{\sigma}}^2} \right], 
\end{equation}
Performing a Hubbard-Stratonovich transformation~\cite{altland2010condensed}, we obtain,
\begin{equation}
    Z(\beta) = \frac{2^n e^{\beta (n-\frac{1}{2})}}{\sqrt{2\pi\beta n}} \int_{-\infty}^{\infty} \mathrm{d} u e^{-\frac{u^2}{2\beta n}} \mathbb{E}_{\bm{\sigma}} \left[ e^{iu \epsilon_{\bm{\sigma}}/n}\right] 
\end{equation}
As discussed in App.~\ref{app:autocorr} and \ref{app:mean-field}, the characteristic function $\phi(u) = \mathbb{E}_\sigma \left[e^{i u \epsilon_{\bm{\sigma}}/n}\right]$ converges to $e^{-|u|}$ for $1\ll |u| \ll n$. This allows us to interchange the thermodynamic limit with the integral, which yields, 
\begin{align}
    Z(\beta) &= \frac{2^n e^{\beta (n-\frac{1}{2})}}{\sqrt{2\pi \beta n}} \left[ \int_{-\infty}^\infty \mathrm{d} u \phi(u) + o(1)\right]  \\
    & =2^n e^{\beta (n-\frac{1}{2})} \sqrt{\frac{2\pi }{\beta n}} p(0) [1 + o(1)]
\end{align}
where $p(0) \approx 0.079$. The free energy is thereby given as,
\begin{equation}
    F(T) = -T \log Z(\beta) = -n\left(T\log 2 + 1\right) + \frac{T}{2} \log n + O(1)
\end{equation}
with the leading order extensive. 

We can compare our computation to a more conventional model, which is $H_1 = \sum_{m} \epsilon_m \sigma_m$ with bounded dispersion $\epsilon(q)$. We see that $E_{\max} = \sum_m \epsilon_m = O(n)$; furthermore, $\frac{1}{\sqrt{n}}\sum_m \epsilon_m \sigma_m$ converges to a Gaussian by the CLT. Therefore, $\langle H_1^{2k}\rangle = O(n^k)$, and $E_{\max} /\sqrt{\langle H_1^2\rangle} = O(\sqrt{n})$. The free energy is likewise extensive, with $F_1(T) = -T \sum_m \log \left[2\cosh \left(\epsilon_m /T \right)\right]=O(n)$. 

\section{Exact Solution and Asymptotic Relaxation of Autocorrelators}
\label{app:autocorr}

We start from the third quantization form of the unitary Liouvillian in terms of the Fourier modes $\hf_{q_m}$, as introduced in Eq.~\eqref{eq:liouvillian}, 
\begin{equation}
\mathcal L^{\dagger}=\frac{2 i}{n}\mathcal{P}\mathcal{J}.
\end{equation}
where
\begin{align}
 \mathcal{P}&=\sum_{m=1}^n \cot \frac{q_m}{2}\mathcal{P}_m = \sum_{m=1}^n \cot\frac{q_m}{2}(\hat f_{q_m}^\dagger\hat f_{-q_m}^\dagger+\hat{f}_{-q_m}\hat f_{q_m}),
 \\
 \mathcal{J}&=\sum_{m=1}^n \cot\frac{q_m}{2}\mathcal J_m =\sum_{m=1}^n \cot \frac{q_m}{2} \left(\hat f_{q_m}^\dagger\hat f_{q_m} -\hat f_{-q_m}^\dagger\hat f_{-q_m}\right). &&
\end{align}
Since all $\mathcal J_m$ commute with both $\mathcal{P}$ and $\mathcal{J}$, their eigenvalues $\bm{J}= (J_1, \cdots, J_n), J_m\in\{-1,0,1\}$ label the invariant sectors of the operator space~\cite{Ozaki2026}:
\begin{equation}
    \begin{cases}
     & \hf^\dagger_{q_m}, \ J_m = 1\\
     & \hf^\dagger_{-q_m }, \ J_m = -1 \\
     & \{\mathbb{I}, \hf^\dagger_{q_m} \hf^\dagger_{-q_m}\} , \ J_m = 0\\
    \end{cases}
\end{equation}
The pairing operator $\mathcal{P}$ acts non-trivially only on $J_m=0$ sectors, where it creates transition between the empty and doubly occupied states. For a fixed configuration $\bm{J}$, this two-level transition is governed by the following two-dimensional block, 
\begin{equation}
 \mathcal L^{\dagger}_m(\bm J)=\frac{2 i\alpha(\bm J)\cot\frac{q_m}{2}}{n}
 \begin{pmatrix}0&1\\1&0\end{pmatrix}.\label{eq:block_app}
\end{equation}
with $\alpha(\bm J)=\sum_\ell J_\ell \cot\frac{q_\ell}{2}$. 
Consequently, the Liouvillian dynamics reduce to a set of independent two-level problems within each invariant sector. Its eigenvalues are obtained by summing over all these $J_m=0$ sectors,
\begin{equation}
    \Lambda (\bm{J}) = \frac{2i \alpha(\bm{J})}{n}  \sum_{m:\ J_m = 0} \left(s_m \cot \frac{q_m}{2} \right), \quad s_m = \pm 1
\end{equation}
with the corresponding eigenvectors,
\begin{equation}
    |\Lambda(\bm{J}) \rangle = \prod_{m=1}^n \mathcal{F}_{m, \pm}^\dagger|0 \rangle, \quad \mathcal{F}^\dagger_{m, \pm}= \begin{cases}
     & \hf^\dagger_{q_m}, \ J_m = 1\\
     & \hf^\dagger_{-q_m }, \ J_m = -1 \\
     & \frac{1}{\sqrt{2}}\left( \mathbb{I} + s_m \hf^\dagger_{q_m} \hf^\dagger_{-q_m} \right), \ J_m = 0\\
    \end{cases}
\end{equation}
This block-diagonal structure allows us to evaluate the momentum-resolved autocorrelators exactly. Under the third quantization formalism, the autocorrelator of an initial single momentum mode $\hf_{\sigma q_m}^\dagger, (\sigma = \pm 1)$, can be expressed as,
\begin{equation}
    C_{\sigma q_m}(t) = \langle 0 | \hf_{\sigma q_m} \hf^\dagger_{\sigma q_m}(t)|0 \rangle. 
\end{equation}
The initial state $\hf_{\sigma q_m}^\dagger$ is associated with the invariant sector specified by $J_m = \sigma, J_\ell = 0$ for any $\ell \ne m$. Thus $\alpha(\bm{J})$ simplifies to $\sigma \cot (q_m /2)$. Using the independent two-level structure within each sector, we obtain the exact time-evolution,
\begin{equation}
    \hf_{\sigma q_m}^\dagger(t) = e^{\mathcal{L}^\dagger t} \left[\hf^\dagger_{\sigma q_m} \right] =  \hf^\dagger_{\sigma q_m}  \prod_{\ell \ne m}  \left(\cos \phi_{m \ell}+ i\sigma \sin \phi_{m \ell} \hf^\dagger_{q_\ell} \hf^\dagger_{-q_\ell} \right)
    \label{eq:momentum_mode_evo_app}
\end{equation}
with 
\begin{equation}
    \phi_{m, \ell} = \frac{2t}{n}\cot\frac{q_m}{2} \cot\frac{q_\ell}{2}. 
\end{equation}
This expression demonstrates that the initial momentum mode remains singly occupied throughout the evolution, while every other momentum pair exhibits coherent oscillations between its empty and doubly occupied states. The autocorrelation function is then obtained by taking the overlap with the initial state,
\begin{equation}
 C_{q_m}(t) = C_{-q_m}(t)
 =\prod_{\ell \ne m}\cos\!\left(\phi_{m, \ell}\right) .
 \label{eq:momentum-correlation}
\end{equation}
The single local Majorana autocorrelation function can be related to the momentum-resolved autocorrelation through,
\begin{equation}
C_\mathrm{loc}(t) = \langle \gamma_j |\gamma_j (t)\rangle 
 =\frac{1}{2n} \sum_{m=1}^n \left(C_{q_m}(t) + C_{-q_m}(t) \right) = \frac{1}{n} \sum_{m=1}^n\prod_{\ell \ne m}\cos \phi_{m,\ell}
 \label{eq:correlation_relation}.
\end{equation}
We now investigate the asymptotic relaxation of these autocorrelators in the thermodynamic limit. To do so, we take the limit $n\to\infty$ while keeping the root momentum $q_m\to q$ fixed, with $0<q<\pi$. For each fixed $\ell$, this results in $\cot(q_\ell/2)/n\to4/[\pi(2\ell-1)]$. Thus the momentum-resolved autocorrelator becomes an infinite product, 
\begin{equation}
C_q(t) =\prod_{\ell=1}^\infty
    \cos\!\left[\frac{8t\cot(q/2)}{\pi(2\ell-1)}\right].
 \label{eq:momentum-limit}
\end{equation}
We claim that the momentum-resolved autocorrelation function displays an exponential decay at late times. To see this, let's take the logarithm of the magnitude and treat the sum as a continuum integral. It gives
\begin{align}
 \log\bigl| C_q(t) \bigr|
 &=\sum_{m=1}^\infty\log\left|\cos\frac{8t\cot(q/2)}{\pi(2m-1)}\right|,
 \label{eq:logcorrelation}\\
 &\simeq\frac{4t\cot(q/2)}\pi
                \int_0^\infty\frac{\log|\cos u|}{u^2}\,du
 =-2t\cot\frac q2.
 \label{eq:continuum-envelope}
\end{align}
The continuum approximation stands as $t \cot \left( q/2\right) \gg 1$. Therefore we analytically show that the autocorrelator has an exponential envelope, 
\begin{equation}
  \lim_{n \to \infty}|C_q (t)|\sim  e^{-2 t\cot\frac q2}, 
  \quad  (t\cot \frac{q}{2} \gg 1).
 \label{eq:momentum_envelope}
\end{equation}
We next consider the asymptotic behavior of the local Majorana autocorrelator. Motivated by Eq.~\eqref{eq:correlation_relation}, we approximate the momentum-resolved contributions by their exponential relaxation envelopes. Substituting the asymptotic exponential form Eq.~\eqref{eq:momentum_envelope} into Eq.~\eqref{eq:correlation_relation}, and replacing the momentum sum by a continuum integral yields, 
\begin{equation}
    C_\mathrm{loc}(t) \sim \frac{1}{n}\sum_{m=1}^n e^{-2t \cot \frac{q_m}{2}}\to\int_{0}^1 e^{-2t\cot \pi x / 2}dx=\frac{2}{\pi}\left[\operatorname{Ci}(2t)\sin(2t)+\left(\frac{\pi}{2}-\operatorname{Si}(2t)\right)\cos (2t)\right],
\end{equation}
where
\begin{equation}
    \operatorname{Ci}(x)= -\int_{x}^\infty \frac{\cos(\tau)}{\tau}d\tau,\quad \operatorname{Si}(x)= \int_{0}^x \frac{\sin(\tau)}{\tau}d\tau.
\end{equation}
At late times $t\to \infty$ , 
\begin{equation}
    \operatorname{Ci}(2t)\sim\frac{\sin 2t}{2t},\quad \operatorname{Si}(2t)\sim \frac{\pi}{2}-\frac{\cos 2t}{2t},
\end{equation}
we obtain the late time asymptotic form of the ``local'' autocorrelator,
\begin{equation}
    \langle \gamma_j |\gamma_j (t)\rangle \sim\frac{1}{\pi t}. 
\end{equation}
We emphasize that, although this approximation correctly captures the algebraic scaling $C_\mathrm{loc}(t) \sim 1/t$, the predicted amplitude deviates from that obtained through exact numerical simulation in the thermodynamic limit. This discrepancy arises from replacing the momentum-resolved autocorrelators with their asymptotic exponential envelope. This approximation might break down for a few slowly-relaxing modes at fixed $t$.

\section{Operator Growth and Moment Generating Functions}
\label{app:operator_growth}

In this Section, we present the detailed analysis of operator size distribution evolution and its corresponding OSMGF. As mentioned in the maintext, autocorrelators cannot provide a full picture of how a simple operator spreads into longer Majorana strings. Thus the operator size distribution and OSMGF capture a more comprehensive perspective of operator growth dynamics. In the following, we investigate the operator growth for two types of initialization: an initial momentum-resolved mode $\hf_q^\dagger \ket{0}$ and local mode $\ket{\gamma_j}$. 

\paragraph{Momentum-resolved mode} We initialize the dynamics from a single momentum mode, $\ket{\psi(0)}=\hf^\dagger_{q_m}\ket{0}$. By inspecting its exact evolution in Eq.~\eqref{eq:momentum_mode_evo_app}, we observe that at any fixed time $t$, its operator size takes the following form,
\begin{equation}
    S = 1+2\sum_{\ell \ne m} B_\ell, 
\end{equation}
where $B_\ell$ are independent random variables, indicating whether the corresponding sector $\ell$ is doubly occupied, with $P(B_\ell = 1) = \sin^2 \phi_{m \ell}$. Intuitively, the operator growth process of our model can be interpreted in terms of independent biased ``coin'' tosses: each momentum pair corresponds to a coin with a time-dependent probability $\sin^2 \phi_{m \ell}$ of landing on heads, contributing an occupied pair, while tails correspond to an empty state.
Thereby, at any fixed time, the operator size follows a shifted Poisson-binomial distribution, 
\begin{equation}
    P_{q_m}(S=1+2k,t)= \sum_{\substack{A\subset\{1,\ldots,n\}\setminus m\\|A|=k}} \prod_{\ell \in A} \sin^2 \phi_{m \ell} \prod_{\ell \in \bar{A}} \cos^2 \phi_{m \ell}.
 \label{eq:size_distribution_momentum}
\end{equation}
Based on the operator size distribution in Eq.~\eqref{eq:size_distribution_momentum}, we can further derive the expected value and the variance of the operator size. Defining, 
\begin{equation}
    E_m = \sum_{\ell \ne m} \sin^2 \phi_{m \ell}, \quad V_m = \sum_{\ell \ne m} \sin^2 \phi_{m \ell} \cos^2 \phi_{m \ell}. 
\end{equation}
we obtain that, 
\begin{align}
\mathbb{E}[S|q_m]&=1+2 E_m, \label{eq:mean}\\
\mathrm{Var}[S|q_m]&=4 V_m .
 \label{eq:variance}
\end{align}

Beyond the first two moments, we can characterize the full statistics of operator growth and its asymptotic thermodynamic scaling by introducing the operator size moment generating function (OSMGF). For an initial momentum mode $\ket{\psi_m(0)}=\hf_{q_m}^\dagger\ket{0}$, the OSMGF is defined as,
\begin{equation}
 Z_\mu(t;q_m)=\bra{\psi_m(t)}e^{-\mu S}\ket{\psi_m(t)}.
 \label{eq:MGF}
\end{equation}
where $\mu$ can be thought of as the chemical potential in the operator space. Serving as a dual to the size distribution $P_{q_m}(S, t)$, the OSMGF encodes the complete statistical information of operator growth, as all $r$-th order moments can be extracted by taking $r$-th derivatives with respect to $\mu$, 
\begin{equation}
    \mathbb{E}[S^r \,|\, q_m] = (-1)^r \partial_\mu^r Z_\mu(t;q_m)\big|_{\mu=0}
\end{equation}
Using the exact time-evolved state in Eq.~\eqref{eq:momentum_mode_evo_app}, we can exactly evaluate $Z_\mu(t; q_m)$. As discussed above, the root mode $\hf^\dagger_{q_m}$ contributes one unit of size; and each other pair contributes zero with probability $\cos^2 \phi_{m\ell}$ and two with probability $\sin^2 \phi_{m \ell}$. Thus the OSMGF takes a factorized form, 
\begin{equation}
    Z_\mu(t;q_m) = e^{-\mu}\prod_{\ell\ne m}
    \left(\cos^2 \phi_{m\ell}(t) + e^{-2\mu}\sin^2 \phi_{m\ell}(t)\right).
    \label{eq:momentum-Z}
\end{equation}
We then show that this moment generating function has a universal scaling with $x=t \cot (q_m/2)$ in the thermodynamic limit. Taking $n \to \infty$ while keeping $q_m \to q$ fixed, the OSMGF approaches the following universal form,
\begin{equation}
 \lim_{\substack{n\to\infty}}Z_\mu(t;q_m)
 =e^{-\mu}\prod_{\ell=1}^\infty
 \left[1-(1-e^{-2\mu})\sin^2\!\left(\frac{8x}{\pi(2\ell-1)}\right)\right].
 \label{eq:Z-limit}
\end{equation}
For any fixed $0<\mu<\infty$, each factor is at least $e^{-2\mu}$, so each term has a well-defined logarithm value. At late times, we can again take the continuum limit, obtaining,
\begin{equation}
 \log Z_\mu(t; q_m) \sim -\mu + \frac{1}{2}\int_{0}^{\infty} \mathrm{d}y \log \left[1-(1-e^{-2\mu}) \sin^2 (\frac{8x}{\pi y})\right] =-\mu - 4x (1-e^{-\mu}).
 \label{eq:Z-scaling}
\end{equation}
Therefore, the OSMGF exhibits a universal exponential relaxation at late times, with a decay rate of $4(1-e^{-\mu})\cot(q/2)$. 
Interestingly, the leading asymptotic form in Eq.~\eqref{eq:Z-scaling} coincides with the logarithm of the moment generating function of a shifted Poisson process with event rate 4 per scaled time $x=t \cot (q/2)$. 
This correspondence suggests an emergent Poisson-like structure in the late time operator growth of the disorder-free SYK model.

\paragraph{Local Majorana mode} We now turn to the operator growth dynamics initialized from a single local Majorana mode, $\ket{\psi(0)}=\ket{\gamma_j}$. We again use the fact that the local mode can be expressed as a superposition of momentum modes, 
\begin{equation}
 \ket{\gamma_j}=\frac1{\sqrt{2n}}\sum_{m=1}^n\sum_{\sigma=\pm1}
 e^{- i\sigma q_m j}\hat f_{\sigma q_m}^\dagger\ket0.
\end{equation}
Following Eq.~\eqref{eq:momentum_mode_evo_app}, the operator evolution of a local mode can be exactly extracted as,
\begin{equation}
 \ket{\gamma_j(t)}=\frac1{\sqrt{2n}}\sum_{m,\sigma}
 e^{- i\sigma q_m j}\hat f_{\sigma q_m}^\dagger
 \prod_{\ell\ne m}\bigl[\cos\phi_{m \ell}
       + i\sigma\sin \phi_{m \ell} \hf^\dagger_{q_\ell} \hf^\dagger_{-q_\ell}]\ket0.
 \label{eq:state}
\end{equation}
Although the local Majorana operator evolves as a coherent superposition of different momentum-resolved components, these components remain in mutually orthogonal invariant sectors. Consequently, the local operator size distribution is simply the average of all the momentum-resolved distributions,
\begin{equation}
    P(S=1+2k,t)=\frac{1}{n} \sum_{m=1}^{n} \sum_{\substack{A\subset\{1,\ldots,n\}\setminus m\\|A|=k}} \prod_{\ell \in A} \sin^2 \phi_{m \ell} \prod_{\ell \in \bar{A}} \cos^2 \phi_{m \ell}.
 \label{eq:size_distribution}
\end{equation}
where $\bar{A} = \{1, \ldots, n\}\setminus m \setminus A$. Notably, the resulting distribution is independent of the Majorana label $j$, respecting the twisted translational symmetry of the model.

\begin{figure}
    \centering
    \includegraphics[width=0.8\linewidth]{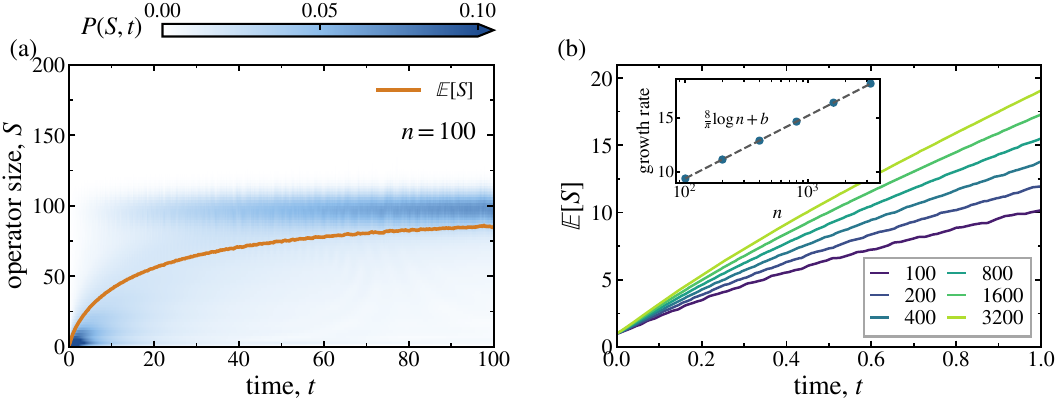}
    \caption{Operator growth of an initial local Majorana mode in the disorder-free SYK model. (a) The average operator size $\mathbb{E}[S]$ (orange curve) grows toward $n=100$ on an $O(n)$ timescale, with the heatmap presenting the evolved operator size distribution $P(S, t)$. (b) $\mathbb{E}[S]$ exhibits an approximately linear early-time growth, with a rate that increases with system size. The inset shows that the numerically extracted growth rate scales logarithmically with $n$, consistent with the analytical prediction indicated by the dashed line. }
    \label{fig:operator_size}
\end{figure}

From Eq.~\eqref{eq:size_distribution}, the mean and variance of the local operator size follow directly from the momentum-resolved moments $E_m(t)$ and $V_m(t)$ via the law of total expectation and total variance:
\begin{align}
\mathbb{E}[S]&=1+\frac2n\sum_m E_m, \label{eq:mean_local}\\
 \mathrm{Var}[S]&=4\left[\frac1n\sum_m V_m
       +\frac1n\sum_m E_m^2-\left(\frac1n\sum_m E_m\right)^2\right].
 \label{eq:variance_local}
\end{align}
Finally, the momentum dependence of the relaxational rate has an important consequence for the thermodynamic scaling of the mean operator size. Focusing on the early-time regime (with $t$ fixed as $n \to \infty$), we find, 
\begin{equation}
    \mathbb{E}[S]\simeq \frac{8t}{\pi}\log n,
    \label{eq:mean_largen}
\end{equation}
which exhibits a logarithmic enhancement of the growth rate with system size $n$. This $\log n$ scaling stems from the proliferation of ``fast'' modes near $q = 0$ as $n$ increases, which dominate the early-time spreading of $\gamma_j$. In contrast to a single momentum-resolved mode, whose growth rate remains $\mathcal{O}(1)$ for fixed $q_m$, a local Majorana operator simultaneously probes the full spectrum of timescales, leading to qualitatively distinct thermodynamic scaling. Fig.~\ref{fig:operator_size} displays the exact numerical results for the early time operator growth, confirming this logarithmic dependence of the growth rate. 
 
\section{Dissipative autocorrelators and their asymptotic behavior}
\label{app:dissipative_autocorr}

In this section, we present the detailed derivation of the autocorrelators in the presence of dissipation. The dissipative operator dynamics are governed by the Lindblad master equation introduced in Eq.~\eqref{eq:Liouvillian_dissipation}, with jump operators $L_i = \sqrt{\Gamma}\Pi \gamma_i$. To express the dissipator in the third quantized form, we first inspect its action on an arbitrary Majorana string $O_{\bm{\alpha}} = \gamma_1^{\alpha_1} \cdots \gamma_{2n}^{\alpha_{2n}}$, where $\alpha_j \in \{0, 1\}$: 
\begin{equation}
     \mathcal{D}^\dagger \left[O_{\bm{\alpha}}\right] =  \Gamma \sum_j \left(\gamma_j \Pi O_{\bm{\alpha}} \Pi \gamma_j - O_{\bm{\alpha}} \right) = \Gamma \sum_j \left(\left(-1 \right)^{\alpha_j} -1 \right) O_{\bm{\alpha}} = -2\Gamma \left(\sum_j \alpha_j \right)O_{\bm{\alpha}},
    \label{eq:dissipator_action}
\end{equation}
observing that the dissipative term is proportional to the size of the Majorana string. In the third quantization language, this is equivalent to the occupation number of the auxiliary fermions. Consequently, the full dissipative Liouvillian takes the compact form, 
\begin{equation}
\mathcal L^{\dagger}=\frac{2 i}{n}\mathcal{P}\mathcal{J} - 2 \Gamma \mathcal{N}.
\label{eq:Lindblad_dissipation_fourier}
\end{equation}
The dissipative Liouvillian remains exactly solvable since every $\mathcal{J}_m$ commutes with $\mathcal{N}$, which preserves the invariant sector structure labeled by $\bm{J}$. Unlike in the unitary case, the singly occupied sectors ($J_m = \pm 1$) now acquire an exponential factor $e^{-2\Gamma t}$ during evolution. Meanwhile, the $J_m = 0$ sectors evolve within the two-dimensional subspace spanned by the empty and doubly occupied states, governed by the effective Liouvillian,
\begin{equation}
    \mathcal{L}_m^\dagger = 
 \begin{pmatrix}
 0&\frac{2 i}{n} \alpha(\bm J)\cot\frac{q_m}{2}\\
 \frac{2 i}{n} \alpha(\bm J)\cot\frac{q_m}{2}& -4\Gamma
 \end{pmatrix},
 \label{eq:block_dissipation}
\end{equation}
where $\alpha(\bm{J}) = \sum_m J_m \cot (q_m/2)$, as defined in the unitary case.
Following this structure, we can exactly solve the dissipative operator evolution initialized from a single momentum mode $\hf^\dagger_{\sigma q_m}$, 
\begin{equation}
    e^{t \mathcal{L}^\dagger}\left[\hf^\dagger_{\sigma q_m} \right]= e^{-2 \Gamma t} \hf^{\dagger}_{\sigma q_m} \prod_{\ell \ne m} e^{-2 \Gamma t} \left(\cosh \Phi_{m \ell} + \frac{\Gamma}{ \omega_{m \ell}} \sinh \Phi_{m \ell} + \frac{i \sigma}{n\omega_{m \ell}} \cot \frac{q_m}{2} \cot \frac{q_\ell}{2} \sinh \Phi_{m\ell} \hf^\dagger_{q_\ell} \hf^\dagger_{-q_\ell} \right),
\end{equation}
where 
\begin{equation}
    \Phi_{m \ell} = 2 \omega_{m \ell} t, \quad \omega_{m \ell} = \sqrt{\Gamma^2 - \left(\frac{1}{n}\cot \frac{q_m}{2} \cot \frac{q_\ell}{2} \right)^2}.
\end{equation}
Therefore the momentum-resolved autocorrelators are
\begin{equation}
    C_{\sigma q_m} (t) =\bra{0} \hf_{\sigma q_m} \hf^\dagger_{\sigma q_m}(t)\ket{0}= e^{-2\Gamma t} \prod_{\ell \ne m} \left[e^{- 2 \Gamma t} \left( \cosh \Phi_{m \ell} + \frac{\Gamma}{ \omega_{m \ell}} \sinh \Phi_{m \ell}\right)\right],
\end{equation}
which preserves the reflection symmetry $C_{q_m}(t) = C_{-q_m}(t)$. Without loss of generality, we focus on the autocorrelators of positive momentum $q_m \in (0, \pi)$ in the subsequent discussion. 

We proceed to investigate the late time asymptotic form of the autocorrelators in the thermodynamic limit ($n \to \infty, q_m \to q$). We have,
\begin{equation}
    \omega_{m \ell}  \to \sqrt{\Gamma^2 - \left( \frac{4 \cot\left(q/2\right) }{\pi (2\ell -1)} \right)^2}.
\end{equation}
The momentum sectors inside the product fall into three distinct dynamical regimes: the underdamped ($\im\, \omega_{m \ell} > 0$), critical ($\omega_{m \ell} = 0$) and overdamped ($\omega_{m \ell} > 0$) regimes, 
\begin{align}
    C_{q}(t) &\simeq \exp \left( -2\Gamma t - 2t \sum_{\ell =1}^{\infty} \left( \Gamma - \re\!\ \omega_{m \ell }\right) \right) \prod_{\ell:\!\ \omega_{m \ell} > 0}  \frac{1+ \Gamma / \omega_{m \ell}}{2} \\
    &\prod_{\ell : \omega_{m \ell} = 0} (1+ 2\Gamma t) \prod_{\ell : \!\ \im \!\ \omega_{m \ell} > 0} \left( \cos |\Phi_{m \ell}| + \frac{\Gamma}{| \omega_{m \ell}|} \sin |\Phi_{m \ell} |\right). 
\end{align}
We are particularly interested in the asymptotic behavior near $q=\pi$. As discussed in the main text, the single-particle dispersion vanishes near this momentum, giving rise to the slowest relaxation dynamics. For $q$ sufficiently close to $\pi$, almost all the sectors become overdamped, therefore the autocorrelators have the following leading orders at late times $\Gamma t \gg 1$, 
\begin{align}
    \log |C_q(t)| &\simeq -2\Gamma t - \frac{16 t\cot^2(q/2)}{\pi^2 \Gamma}\sum_{\ell = 1}^\infty \frac{1}{(2\ell -1)^2} + O\left(\frac{1}{\Gamma t}\right) \\
    &\simeq -2\Gamma t - \frac{  t(\pi -q)^2}{2 \Gamma}
\end{align}
which exactly gives the quadratic relaxation dispersion in Eq.~\eqref{eq:momentum_dissipative_autocorr_asym}. 

Lastly, we turn to the dissipative autocorrelator of a local operator. As in the unitary case, the ``local'' autocorrelators can be approached via averaging the momentum-resolved contributions, as introduced in Eq.~\eqref{eq:autocorr_relation}. As we discussed before, the late time dynamics will be dominated by the slowest modes near $q=\pi$, therefore we can approximate the local autocorrelators as,
\begin{align}
    C_\mathrm{loc} (t) &= \frac{1}{\pi} \int_0^\pi \mathrm{d}q \ C_q(t)  \simeq \frac{e^{-2\Gamma t}}{\pi} \int_0^\pi \mathrm{d}x \, e^{-x^2 t/2\Gamma} \\
    &\simeq \frac{e^{-2\Gamma t}}{\pi} \int_0^\infty \mathrm{d}x \, e^{-x^2 t/2\Gamma} = e^{-2\Gamma t} \sqrt{\frac{\Gamma}{2\pi t}}
\end{align}
which recovers the $\sqrt{1/t}$ scaling as introduced in Eq.~\eqref{eq:local_dissipative_autocorr_asym}. 

\section{Detailed mean-field computations}
\label{app:mean-field}

We now present the details of the mean-field computation in Section~\ref{sec:stochastic_CFT}. We will derive the distribution of the random field variable $h$ in both the unitary and dissipative case.

Recall that
\begin{equation}
h^{(m)} = \frac{1}{n}\sum_{m^\prime \neq m} \epsilon_{m^\prime} \sigma_{m^\prime},
\end{equation}
where each $\sigma_m$ takes values $\pm 1$ independently. We first note that we can drop the condition $m^\prime \neq m$ and simply sum $m^\prime$ from $1$ to $n$ in the thermodynamic limit $n\to \infty$ if $q_m\to q$ for some fixed $q$ as this limit is taken. This is because the difference $\frac{1}{n}\epsilon_m$ vanishes in this limit. (It would not vanish if we fix $m$ as $n\to\infty$; however, in that case $q_m \to 0$, which is not physical for our purpose.)

We now prove that, with $\{\sigma_m\}_{m=1}^{+\infty}$ being independent random signs,
\begin{equation}
S_n=\frac{1}{n}\sum_{m=1}^{n} \cot\left(\frac{(2m-1)\pi}{4n}\right) \sigma_m \xrightarrow{d} h,
\end{equation}
where $h$ can be expressed as
\begin{equation}
h = \frac{4}{\pi} \sum_{m=1}^{+\infty} \frac{\sigma_m}{2m-1}.
\end{equation}
To see this, we have
\begin{equation}
h-S_n = \frac{4}{\pi}\sum_{m=n+1}^{+\infty}\frac{\sigma_m}{2m-1} + \frac{1}{n} \sum_{m=1}^n g\left(\frac{(2m-1)\pi}{4n}\right) \sigma_m,
\end{equation}
where we have defined $g(x) = \frac{1}{x}-\cot x$. We note that from $\sin x \leq x \leq \tan x$, $g^\prime(x) = \frac{1}{\sin^2 x}-\frac{1}{x^2} \geq 0$, and $g(\pi/2)=\frac{2}{\pi}$, $0<g(x) \leq \frac{2}{\pi}$ for all $x\in(0,\pi/2]$.
As a result,
\begin{equation}
\mathbb{E}|h-S_n|^2 \leq \frac{16}{\pi^2}\sum_{m=n}^{+\infty}\frac{1}{(2m+1)^2} + \frac{1}{n^2}\sum_{m=1}^n \frac{4}{\pi^2} \to 0.
\end{equation}
This establishes that $S_n\to h$ in $L^2$, and therefore in distribution.

As a result, the characteristic function of $h$ is
\begin{equation}
\phi_h(x) = \mathbb{E}[e^{ihx}] = \prod_{m=1}^{+\infty} \cos\left(\frac{4x}{\pi(2m-1)}\right).
\end{equation}
We see that $\phi_h(x)$ as a function of $x$ is real and even. We have, in fact, already considered this infinite product in Eq.~\eqref{eq:momentum-limit}. Following the same argument as App.~\ref{app:autocorr}, we see that $|\phi_h(x)| \sim e^{-|x|}$ as $|x| \gg 1$.

We now derive the mean field $h(t)$ in the dissipative case. Recall that
\begin{equation}
C_{q_m}(t) = \frac{1}{2^{n-1}}\mathrm{Tr}\left[\tilde\gamma_{q_m}(t) \tilde\gamma_{q_m}^\dagger\right] = \frac{1}{2^{n-1}} \sum_{\hat{\boldsymbol{\sigma}}} \mathrm{Tr}\left[\tilde\gamma_{q_m}(t) \tilde\gamma_{q_m}^\dagger P_{\hat{\boldsymbol{\sigma}}}\right],
\end{equation}
where the operator $P_{\hat{\boldsymbol{\sigma}}}$ is the projector into the subspace spanned by $|\hat{\boldsymbol{\sigma}},\sigma_m=\pm 1\rangle$, so $[P_{\hat{\boldsymbol{\sigma}}}, \tilde\gamma_{q_m}]=0$ and $P_{\hat{\boldsymbol{\sigma}}} \tilde\gamma_{q_m}^\dagger = |\hat{\boldsymbol{\sigma}},\sigma_m=-1\rangle \langle \hat{\boldsymbol{\sigma}},\sigma_m=+1|$. As a result,
\begin{equation}
C_{q_m}(t) = \frac{1}{2^{n-1}}\sum_{\hat{\boldsymbol{\sigma}}} \Tr \left\{ \tilde{\gamma}_{q_m} e^{\mathcal{L}t}[|\hat{\boldsymbol{\sigma}},\sigma_m=-1\rangle \langle \hat{\boldsymbol{\sigma}},\sigma_m=+1|] \right\}.
\end{equation}
The Hamiltonian satisfies
\begin{equation}
[H,P_{\hat{\boldsymbol{\sigma}}} \tilde\gamma_{q_m}^\dagger] = \left(E_{(\hat{\boldsymbol{\sigma}},\sigma_m=-1)}-E_{(\hat{\boldsymbol{\sigma}},\sigma_m=+1)}\right)P_{\hat{\boldsymbol{\sigma}}} \tilde\gamma_{q_m}^\dagger = -2\frac{\epsilon_{\hat{\boldsymbol{\sigma}}}}{n} \epsilon_{q_m} P_{\hat{\boldsymbol{\sigma}}} \tilde\gamma_{q_m}^\dagger,
\end{equation}
reproducing Eq.~\eqref{eq:Cqm-as-hat-sigma-sum}. The dissipation part would, however, no longer preserve this operator. Let $\mathcal{L}_{m,\pm}[\rho] = L_{m,\pm} \rho L_{m,\pm}^\dagger - \frac{1}{2} \{L_{m,\pm}^\dagger L_{m,\pm},\rho\}$. We get that
\begin{align}
(\mathcal{L}_{m,+} + \mathcal{L}_{m,-})[P_{\hat{\boldsymbol{\sigma}}}\tilde\gamma_{q_m}^\dagger] &
= -2\Gamma P_{\hat{\boldsymbol{\sigma}}}\tilde\gamma_{q_m}^\dagger, \\
(\mathcal{L}_{m^\prime,+} + \mathcal{L}_{m^\prime,-})[P_{\hat{\boldsymbol{\sigma}}}\tilde\gamma_{q_m}^\dagger] & = 2\Gamma\left(P_{f_{m^\prime}\hat{\boldsymbol{\sigma}}} -P_{\hat{\boldsymbol{\sigma}}} \right) \tilde{\gamma}_{q_m}^\dagger, \label{eq:hat-sigma-flipping}
\end{align}
where $f_{m^\prime}$ means flipping $\sigma_{m^\prime} \to -\sigma_{m^\prime}$ in $\hat{\boldsymbol{\sigma}}$. Let us define a stochastic process $\hat{\boldsymbol{\sigma}}(t)$, which consists of $n-1$ independent signs $\sigma_{m^\prime}(t)$ that follow \textbf{telegraph processes}~\cite{kac1974stochastic,weiss2002some}: $\sigma_{m^\prime}(t=0)$ is a random sign $\pm 1$, and the sign has a probability of $2\Gamma \mathrm dt$ of flipping in every interval. Equivalently, $\sigma_{m^\prime}(t) = \sigma_{m^\prime}(0) (-1)^{r_{m^\prime}(t)}$ where $r_{m^\prime}(t) \sim \text{Poisson}(2\Gamma t)$ and is independent of everything else. We can see that this gives us
\begin{equation}
\frac{1}{2^{n-1}}\sum_{\hat{\boldsymbol{\sigma}}}e^{{\cal L}t}[P_{\hat{\boldsymbol{\sigma}}}\tilde{\gamma}_{q_m}^\dagger] = e^{-2\Gamma t} \mathbb{E} \left[\exp\left({2i\epsilon_{q_m}\int_0^t \frac{\epsilon_{\hat{\boldsymbol{\sigma}}(\tau)}}{n}\mathrm d\tau}\right) P_{\hat{\boldsymbol{\sigma}}(t)}\tilde{\gamma}_{q_m}^\dagger \right].
\end{equation}
Given the reasoning in the unitary case, we expect that $\frac{\epsilon_{\hat{\boldsymbol{\sigma}}(t)}}{n}$ ``converges to'' a random process $h(t)$, with
\begin{equation}
h(t) = \frac{4}{\pi} \sum_{m=1}^{+\infty} \frac{\sigma_m(t)}{2m-1},
\end{equation}
where $\{\sigma_m(t)\}_{m=1}^{\infty}$ is a collection of independent telegraph processes. In particular, with an almost identical argument, we can show that for any fixed $t$,
\begin{equation}
\mathbb{E}\left|\int_0^t \left(\frac{\epsilon_{\hat{\boldsymbol{\sigma}}(\tau)}}{n} - h(\tau)\right)\mathrm d\tau\right|^2 \to 0.
\end{equation}
This justifies writing
\begin{equation}
C_q(t) = e^{-2\Gamma t} \mathbb{E} \exp\left({2i\epsilon_q\int_0^t h(\tau)\mathrm d\tau}\right).
\end{equation}
Notably, as
\begin{equation}
\mathbb{E}[\sigma_m(t)\sigma_m(t^\prime)] = e^{-4\Gamma|t-t^\prime|}
\end{equation}
for any individual telegraph process, we have that
\begin{equation}
\mathbb{E}[h(t)h(t^\prime)] = 2 e^{-4\Gamma|t-t^\prime|}.
\end{equation}
As a result,
\begin{equation}
\mathbb{E}\left[\left(\int_0^t h(\tau)\mathrm d\tau\right)^2\right] = \frac{t}{\Gamma} - \frac{1-e^{-4\Gamma t}}{4\Gamma^2}.
\end{equation}
In the limit $\Gamma t \gg 1$, this gives $t/\Gamma$. Therefore, we can intuitively think that the fluctuating field created a random walk-like process that turned $t$ into $\sqrt{t}$. A more quantitative computation would involve actually evaluating the characteristic function of $\int_0^t h(\tau)\mathrm d\tau$. We note that the characteristic function factorizes since $h(t)$ is the sum of a series of independent random variables, while for a single telegraph process~\cite{Ratanov2022},
\begin{equation}
\mathbb{E} \exp\left(ix\int_0^t \sigma_m(\tau) \mathrm d\tau\right) = e^{-2\Gamma t}\left(\cosh\left( t\sqrt{4\Gamma^2-x^2}\right) + \frac{2\Gamma}{\sqrt{4\Gamma^2-x^2}}\sinh\left(t \sqrt{4\Gamma^2-x^2}\right)\right).
\end{equation}
Therefore, evaluating the asymptotic behavior of the dissipative correlator is equivalent to evaluating an infinite product of this kind of factors. The process would be identical to what is done in App.~\ref{app:dissipative_autocorr} and would not be repeated here.

\end{appendix}



\bibliography{ref.bib}


\end{document}